\documentclass[switch]{article}

\usepackage{tabularx}
\usepackage{array}
\usepackage{listings}
\usepackage{stfloats}
\usepackage{longtable}

\usepackage{preprint}
\usepackage{algorithm}
\usepackage{algorithmic}
\usepackage{amsmath, amsthm, amssymb, amsfonts}

\usepackage[american]{babel}
\usepackage{csquotes}
\usepackage[backend=biber,style=apa,natbib=true,uniquename=false]{biblatex}
\usepackage{newtxtext}
\usepackage{newtxmath}
\newcommand{\articletitlefont}{}
\usepackage{newunicodechar}
\usepackage{xcolor}		% colors for hyperlinks
\usepackage[colorlinks = true,
            linkcolor = purple,
            urlcolor  = blue,
            citecolor = cyan,
            anchorcolor = black]{hyperref}	% Color links to references, figures, etc.
\usepackage{booktabs} 		% professional-quality tables
\usepackage{nicefrac}		% compact symbols for 1/2, etc.
\usepackage{microtype}		% microtypography
\usepackage{lineno}		% Line numbers
\usepackage{float}			% Allows for figures within multicol
\usepackage{newfloat}
\DeclareFloatingEnvironment[name={Supplementary Figure}]{suppfigure}
\usepackage{sidecap}
\sidecaptionvpos{figure}{c}

\usepackage{titlesec}
\titlespacing\section{0pt}{12pt plus 3pt minus 3pt}{1pt plus 1pt minus 1pt}
\titlespacing\subsection{0pt}{10pt plus 3pt minus 3pt}{1pt plus 1pt minus 1pt}
\titlespacing\subsubsection{0pt}{8pt plus 3pt minus 3pt}{1pt plus 1pt minus 1pt}

\title{\textbf{Foundation models for predicting human responses: 
\\
When are they useful, and how do they compare with conventional models?}}

\usepackage{eso-pic}
\usepackage{tikz}
\usepackage{xcolor}
\PassOptionsToPackage{colorlinks=true,linkcolor=gray,urlcolor=gray}{hyperref}

\usepackage{titling}
\usepackage{orcidlink}
\usepackage{footmisc}
\newcommand{\Author}[3]{% Name, ORCID, Institution
  \textbf{#1}\textsuperscript{#2}\ \orcidlink{#3} %
}

\author{
  \Author{Zonghan Li}{1}{0000-0003-0253-0139} \and
  \Author{Feng Ji}{1}{0000-0002-2051-5453}
  }
\date{%
  \textsuperscript{1}Department of Applied Psychology and Human Development, University of Toronto, ON, Canada\\
  [4pt]
  \footnotesize \textbf{Corresponding author:} Feng Ji \texttt{<f.ji@utoronto.ca>}\\
}

\begin{document}

\maketitle
\thispagestyle{empty}

\begin{abstract}
Psychological research increasingly involves predicting behavior and psychological characteristics. Conventional models, such as regression and machine-learning models, depend on human data on the outcome collected within the current study and have difficulty using text directly. Foundation models, which are trained on large external datasets, can predict with small samples or with no human data on the outcome, and can use text directly. Here we provide a practical guide to tabular foundation models and large language models (LLMs) for psychological research. Using life satisfaction as a running example, we describe the steps by which each model family produces a prediction and contrast them with conventional models and provide example code. We then compare six foundation models with conventional models on structured participant information across 41 psychological and behavioral outcomes from nine large-scale studies (\textit{N} = 22,622). Across most sample sizes, tabular foundation models matched or outperformed tuned conventional models without study-specific hyperparameter tuning, and zero-shot predictions from LLMs, which require no human data on the outcome, outperformed conventional models fitted to small samples. Based on these results and existing applications, we discuss how to select, use, and evaluate models according to the form of participant information and the availability of human data. We also discuss risks associated with the data on which foundation models are trained and the role psychological researchers can play in developing and evaluating these models. Foundation models expand the predictive toolkit that psychological researchers already use, particularly when samples are small or information is recorded as text.

\end{abstract}
\vspace{0.35cm}

%%%%%%%%%%%%%%%  Main text   %%%%%%%%%%%%%%%
%\linenumbers

\section*{Introduction}

Psychological research increasingly involves predicting people’s behavior and psychological characteristics from information already available about them \citep{rosenbusch2021supervised,lavellehill2025bridging}. Such predictions have been used to identify people at risk of mental-health problems \citep{hill2025mentalhealth} and to impute missing survey responses \citep{enders2025missing,ji2023mar}. Predictions also help anticipate the effects of interventions before they are implemented \citep{ashokkumar2026experiments}. Statistical models, such as linear and logistic regression, and conventional machine-learning models, such as random forests and XGBoost, are widely used for psychological prediction \citep{rosenbusch2021supervised,lavellehill2025bridging,feng2026forests}. We refer to the two together as conventional models. Both learn the relationship between participant characteristics and responses from the participants in the current study, so their accuracy depends on the amount of available human data on the outcome variable. Psychological studies typically have smaller samples than the datasets on which machine-learning methods are usually developed \citep{lavellehill2025bridging,speck2026hype}, and in small samples conventional models often pick up chance variation and make inaccurate predictions for new participants (usually called overfitting in the machine-learning literature; \citealp{speck2026hype,rosenbusch2021supervised}). When no human data on the outcome are available, they cannot produce predictions at all \citep{kim2023surveys}.

Foundation models relax these constraints because they are \textit{pretrained} on massive external datasets before being applied to a specific study \citep{bommasani2021foundation}. A conventional model estimates its parameters from the current study alone, whereas a foundation model reuses parameters (also called weights) that were already estimated on these external data. Two kinds of foundation models are relevant to predicting individual responses. Tabular foundation models, such as TabPFN and TabDPT, are pretrained on millions of synthetic or real-world tables \citep{hollmann2023tabpfn,hollmann2025tabpfn,ma2025tabdpt}. When applied to a new study, they take participants with data on the outcome variable and new participants as a table and predict the responses of the new participants directly. Their potential advantages over conventional models are competitive prediction with small samples and little need for study-specific hyperparameter tuning \citep{hollmann2025tabpfn}. Language foundation models, most prominently large language models (LLMs), are pretrained on large collections of human writing \citep{soldaini2024dolma}. They learn patterns in how people describe their circumstances and express their experiences and views. Their potential advantages over conventional models are the use of the meaning of questionnaire items and participants’ own accounts \citep{peters2024dispositions,wright2026personality}, and initial predictions when no human data on the outcome are available, which is called zero-shot learning \citep{argyle2023many}. In both cases, predictions combine pretraining with information from the current study. Pretraining helps when the study resembles the data the model was pretrained on and can mislead when it does not \citep{wang2025flattening, turkmen2026priors}.

Recent studies show the promise of both model families for predicting psychological and behavioral outcomes, but practical guidance on when and how to use them under different data conditions remains limited. Without hyperparameter tuning (comparing candidate model settings and selecting among them), TabPFN has matched or outperformed conventional models in predicting emotional states, depressive symptoms, and academic achievement \citep{wang2026emotions, li2026charls, yin2026achievement}. LLMs have inferred Big Five traits from brief personal narratives with agreement comparable to ratings by other people \citep{wright2026personality}, and their predictions of experimental effects tracked observed effects across many social-science experiments \citep{ashokkumar2026experiments}. Existing methodological guides in psychology mainly focus on using LLMs for scale development or aggregate participant simulation \citep{brickman2025assessment,lin2026simulators}, leaving a need to explain both tabular foundation models and LLMs in relation to familiar prediction methods. Moreover, most current studies evaluate one model family in one domain, and the relative accuracy of conventional machine-learning models and tabular foundation models remains contested in some settings \citep{kurashkin2026review}. As a result, the field lacks comparisons of these model families on the same data across sample sizes, and thus evidence on the value of pretraining relative to human data collected in the study.

This article provides a practical guide to tabular foundation models and LLMs for psychological prediction and compares them with conventional models on the same data across sample sizes. We begin with conventional models and then introduce tabular foundation models and LLMs, using a running example of predicting life satisfaction from participants’ background characteristics. We describe the steps by which each model family produces a prediction and provide example code for running each model. Specifically for structured participant information (in a tabular format with rows and columns; \citealp{lavellehill2025bridging}), the comparison covers 41 psychological outcomes from 22,622 US participants in nine large-scale studies (ten datasets), using the same structured predictors and the same test set (often called held-out data in the machine-learning literature) for all methods. By varying the sample size, we evaluate prediction with small samples and quantify how many participants conventional models need to match zero-shot predictions from LLMs. We also evaluate LLM predictions with a few participants’ responses included in the prompt as examples. Drawing on these findings and reviews of existing applications, we offer practical guidance organized around the form of participant information, structured or unstructured (such as text), and the availability of human data on the outcome variable. Finally, we discuss the challenges and practical issues associated with using tabular foundation models and LLMs in psychology and propose directions for future research. Table~\ref{tab:terms} lists the technical terms used in this article. We hope this article encourages psychological researchers to examine the value of foundation models in their own research problems and stimulates broader discussion about developing and evaluating these models to meet the needs of psychological research. 

\begin{table}[h]
\centering
\caption{Overview of technical terms.}
\label{tab:terms}
\footnotesize
\setlength{\tabcolsep}{3pt}
\renewcommand{\arraystretch}{1.15}
\begin{tabularx}{\columnwidth}{@{}
>{\raggedright\arraybackslash}p{0.30\columnwidth}
>{\raggedright\arraybackslash}X@{}}
\toprule
\textbf{Term} & \textbf{Explanation} \\
\midrule
Foundation model
& A model trained on broad external data that can be applied to many new prediction problems without being trained again. \\
\addlinespace[2pt]
Pretraining
& Training a model on large external data before the model is applied to a study. The model's parameters are estimated at this stage and then stay unchanged unless the model is fine-tuned. \\
\addlinespace[2pt]
Tabular foundation model
& A foundation model pretrained on many tables. It receives a table of predictors and outcomes for the training set and predicts the outcomes of new participants (e.g., TabPFN, TabDPT, TabFM). \\
\addlinespace[2pt]
Large language model (LLM)
& A foundation model pretrained to predict the next token in text. It predicts a participant's response from a written description of that participant. \\
\addlinespace[2pt]
Prompt
& The text sent to an LLM. It usually contains task instructions, the participant description, the item, and the response scale. \\
\addlinespace[2pt]
Training set
& Participants with data on the outcome variable. Conventional models are fitted to them. Foundation models receive them as input without updating their parameters. \\
\addlinespace[2pt]
Zero-shot and few-shot learning
& Prediction by an LLM from a prompt with no example responses to the item (zero-shot) or with a small number of other participants' responses included in the prompt as examples, or shots (few-shot). \\
\addlinespace[2pt]
In-context learning
& Prediction that uses participants' responses supplied in the input without updating the model's parameters. Tabular foundation models do this with the training set, and LLMs do it in few-shot learning. \\
\addlinespace[2pt]
Fine-tuning
& Further training of a pretrained model on participants' responses, which updates its parameters. \\
\bottomrule
\end{tabularx}

\vspace{2pt}
\raggedright\scriptsize
\textit{Note.} Other terms are defined in Supplementary Table~\ref{tab:glossary}.
\end{table}

\section*{Conventional models: Learning from predictor-outcome pairs}

Consider predicting a person's life satisfaction from their background and current circumstances. Throughout this article, we use a hypothetical study of 500 participants who report their age, employment status, financial strain, and social support. In the prediction model, this information serves as the predictors. Participants’ responses to an item “Overall, how satisfied are you with your life at present?” on a scale from 0 (not at all satisfied) to 10 (completely satisfied) serve as the outcome variable, life satisfaction. Each participant’s predictors and outcome form a predictor-outcome pair (also called an input-output pair in the machine-learning literature). Depending on the research question, this outcome can be predicted as a continuous score (i.e., a regression task) or dichotomized into categories such as satisfied versus dissatisfied (i.e., a classification task). We illustrate statistical models with linear and logistic regression and conventional machine-learning models with tree-based models.

\subsection*{Statistical models: Linear and logistic regression}

Linear regression describes a response through the separate contributions of the predictors. In our case, linear regression predicts a participant's rating as a weighted sum of their age, employment status, financial strain, and social support, plus an intercept. For a categorical outcome (e.g., satisfied vs. dissatisfied), logistic regression applies the same weighted sum to the log-odds (logit) of the outcome to model the probability of each category. Each coefficient captures that predictor's unique linear contribution holding the others constant. Assuming an additive linear form keeps the number of coefficients small, which helps stabilize predictions when data are limited, but it also means the model will miss nonlinear patterns and interactions unless those terms are added explicitly (for instance, an interaction term testing whether social support matters more under high financial strain).

Ordinary least squares (OLS) and standard maximum-likelihood logistic regression estimate these coefficients to best fit the responses in the training set \citep[e.g.,][]{james2021islr}. When the training set is small relative to the number of predictors, however, those estimates can closely fit chance variation and predict new participants poorly. The least absolute shrinkage and selection operator (LASSO; and L1-penalized logistic regression for categorical outcomes) addresses this by adding a penalty on the sum of the absolute coefficients. This penalty shrinks coefficients and can set some to zero to remove the corresponding predictors from the prediction \citep{tibshirani1996lasso}. But it also creates a trade-off between filtering out noise (set some to zero) and attenuating genuine predictive signals (set too much to zero).

\subsection*{Conventional machine learning: Tree-based models and ensembling}

Tree-based machine-learning models capture nonlinear relationships and interactions directly from the data. A decision tree, for example, recursively splits participants into subgroups with similar outcomes \citep[e.g.,][]{james2021islr}. In our example, a tree may first split participants by financial strain and then subdivide only the high-strain group by social support, capturing an interaction automatically. Each new participant follows the splitting rules to a terminal subgroup and receives that subgroup's mean response (for a continuous outcome) or category proportions (for a categorical outcome). 

A decision tree can be unstable: small changes in the training set can alter an early split and cascade through the rest of the tree \citep{feng2026forests}. Repeated splitting can also produce small subgroups that reflect chance patterns rather than relationships that generalize to new participants, leading to overfitting. Tree ensembles address these limitations by combining predictions from many trees. For instance, a random forest (RF; \citealp{breiman2001forests}) fits each tree to a bootstrap sample of the training set (a random sample in which participants can be selected more than once) and averages the resulting predictions to reduce sensitivity to the particular training set \citep{breiman1996bagging}. At each split, it considers only a random subset of predictors (e.g., age and social support), which encourages differences among the trees so that their errors are more likely to offset one another when averaged.

Gradient boosting, implemented in algorithms such as XGBoost \citep{chen2016xgboost} and LightGBM \citep{ke2017lightgbm}, instead builds trees sequentially \citep{friedman2001boosting}. Each new tree learns to correct errors in the predictions made by the preceding trees. For instance, if a participant's reported life satisfaction is 8 and the current prediction is 6, the next tree uses this 2-point error, together with the errors for other participants, to learn how predictions should be adjusted. Unlike linear regression, neither ensembling method summarizes each predictor’s relationship with the outcome through a single coefficient. Additional tools are therefore used to assess which predictors the model relies on overall, such as permutation importance \citep{fisher2019models}, or how predictors contribute to individual predictions, such as SHAP values \citep{lundberg2017unified}.

Tree ensembles may be less suitable for psychological and behavioral prediction when samples are small and measures are noisy, because these conditions make both model fitting and hyperparameter tuning less reliable. First, with small samples and noisy measures, flexible models may learn patterns that fail to hold for new participants \citep{vanderploeg2014data,christodoulou2019systematic,jacobucci2020measurement}. Their ability to capture complex relationships may therefore offer little advantage over simpler regression models. Second, tree ensembles depend on multiple hyperparameters (e.g., tree depth, learning rate, and the number of predictors considered per split) that control how the trees are built and combined \citep{arnold2024hyperparameters,lavellehill2025bridging}. When samples are small, different ways of dividing the data for cross-validation may favor different settings, making it difficult to choose settings that will work well for new participants. Using the same cross-validation results to select settings and report performance can further conceal this uncertainty by making accuracy appear higher than it is \citep{vabalas2019validation}. 

Finally, both conventional model families are constrained by their reliance on numerical predictor-outcome pairs. When participants provide open-ended text such as “I have hardly been in touch with friends lately” or “This job leaves me exhausted” \citep{jackson2022text}, it is challenging for these conventional models to process the language directly. The text should first be converted into numerical predictors via word counts \citep{rathje2024gpt} or embeddings (lists of numbers that represent the meaning of the text; \citealp{kjell2022transformers}) and participants’ life-satisfaction scores to fit the predictor-outcome mapping are still needed. Both approaches require human data on the outcome variable for model fitting, so neither can be fitted when no such data are available.

\begin{figure*}[!t]
\centering
\includegraphics[width=0.9\textwidth]{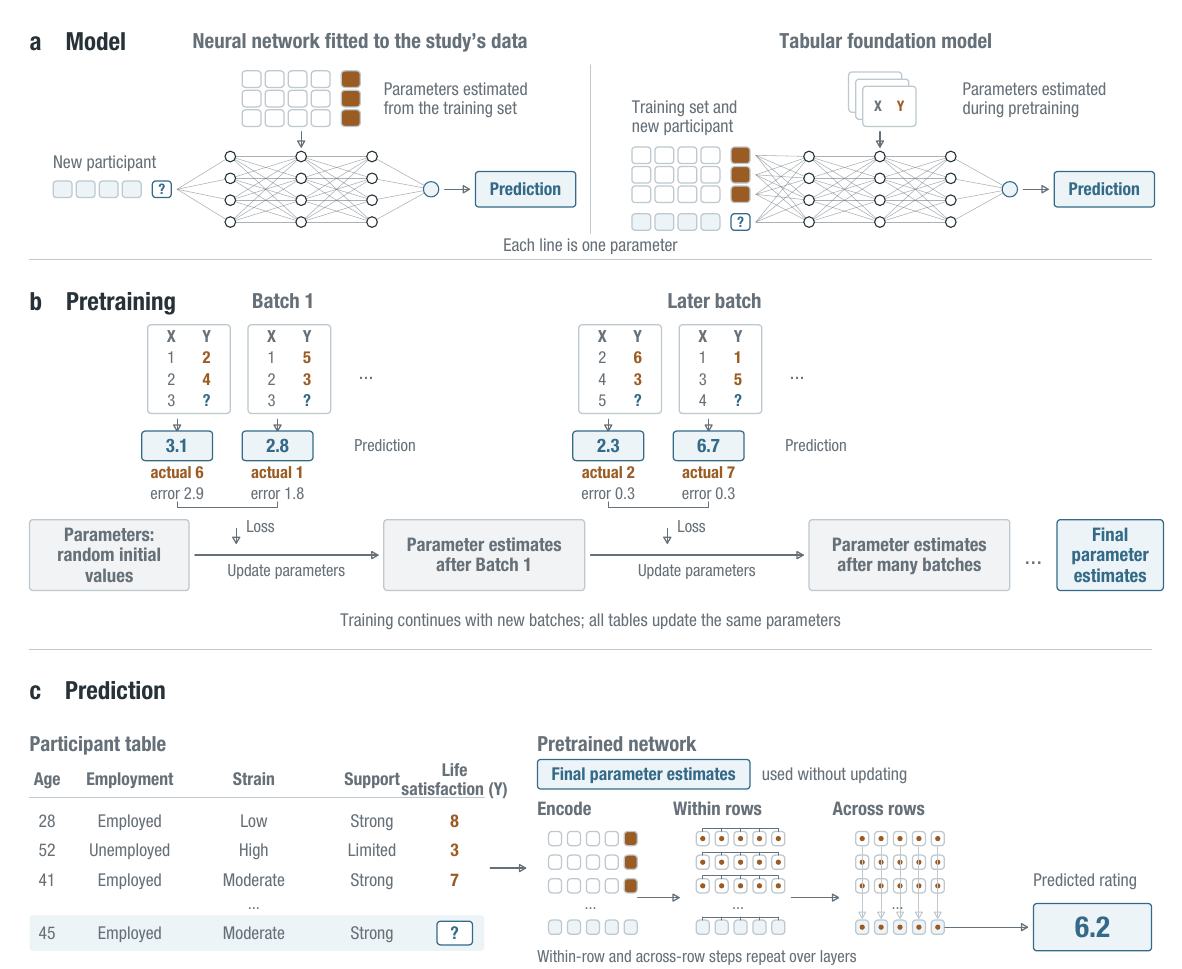}
\caption{\textbf{How a tabular foundation model produces a prediction.} \textbf{a}. A neural network fitted to a study’s data estimates its parameters from the training set, whereas a tabular foundation model uses parameters estimated during pretraining and takes the training set as input. \textbf{b}. During pretraining, the network predicts the withheld outcome in each table, and the prediction errors update a single shared set of parameters. \textbf{c}. During prediction, the parameters stay unchanged while the training set and the new participant pass through the network together. All numerical values are illustrative. Solid orange cells represent known life-satisfaction ratings, whereas small orange dots indicate that information from those ratings has been incorporated into the model’s internal representations (the lists of numbers it computes for each cell).}
\label{fig:tabular}
\end{figure*}

\section*{Foundation models: Bringing pretraining into prediction}

Compared with conventional models fitted only to the current study, a foundation model estimates its parameters beforehand on large external datasets during pretraining \citep{bommasani2021foundation}. Most foundation models are deep neural networks in which inputs pass through multiple layers of calculations to produce a prediction \citep{lecun2015deep}. Training, the machine-learning term for estimating a model's parameters, reduces a loss function that measures prediction error \citep{james2021islr,pargent2023best}, as in regression. When a pretrained foundation model is applied to a psychological study, its parameter estimates are reused without updating. Below, we introduce tabular foundation models and LLMs, which differ in their pretraining data and in how a study's data enter the network. Table~\ref{tab:model_families} compares both families with conventional models.

\subsection*{Tabular foundation models}

Tabular foundation models are pretrained on millions of tabular prediction tasks. After pretraining, a single network can predict unknown outcomes in a new dataset. Such a network can be used in two ways. Its parameters can be further trained on the current study’s data (i.e., fine-tuning in the machine-learning literature). Alternatively, the parameters can stay unchanged while the training set (participants with data on the outcome variable) is supplied as input (Figure~\ref{fig:tabular}a). This is called in-context learning \citep{brown2020fewshot}. We focus on in-context learning because it applies tabular foundation models directly to a psychological dataset without an additional stage of model training.

Pretraining gives the model its ability to predict without updating parameters. During pretraining, each task is a table of predictors ($X$) and an outcome ($Y$). The model receives both $X$ and $Y$ for some rows and only $X$ for the remaining rows. It is trained to predict the withheld outcomes from the known rows. Consider two simple pretraining tables with the same predictor values $X \in \{1, 2, 3\}$. In the first table, $Y$ is 2 at $X = 1$ and 4 at $X = 2$, and the withheld outcome at $X = 3$ is 6. In the second, $Y$ is 5 at $X = 1$ and 3 at $X = 2$, and the withheld outcome at $X = 3$ is 1. Both tables ask for the outcome at $X = 3$, and the correct answers differ. A model that ignored the known rows would output the same prediction at $X = 3$ for both tables and would err on at least one. Accurate predictions therefore require the model to use the known rows of each table.

Prediction errors from many pretraining tables are used to update a single shared set of parameters (Figure~\ref{fig:tabular}b). Training starts from random initial values. In Batch 1, the model might predict 3.1 for the first table and 2.8 for the second, which leaves errors of 2.9 and 1.8. The loss for this batch is the average of these errors, and the shared parameters are updated to reduce the loss. After this process, Batch 1 is discarded. Because each subsequent batch contains new tables with different predictor-outcome relationships, the model cannot reduce its errors by memorizing any single table. After many batches, the model predicts the withheld outcomes of new tables with small errors, so the final parameter estimates encode a general procedure for inferring a table's unknown outcomes from its known rows.

When applied to the life-satisfaction study, the participants in the training set and the new participants pass through the model together, as illustrated for TabPFN in Figure~\ref{fig:tabular}c. Consider a new participant aged 45, employed, with moderate financial strain and strong social support. Within each layer, TabPFN first combines the predictors and the known rating within each row of the training set. It then combines information across rows through attention, which allows information from some participants in the training set to contribute more than information from others. The attention weights depend on the network’s internal representations of the new participant and of each participant in the training set, which are lists of numbers that the network computes from their rows. The within-row and across-row steps repeat across layers and yield the new participant’s predicted rating (6.2 in Figure~\ref{fig:tabular}c). Suppose the study had recruited a different sample, one in which social support barely relates to life satisfaction. The same parameter estimates would then return a different rating for this participant.

Pretraining shapes a tabular foundation model's parameters so that the relationships between predictors and outcomes common in its pretraining tables act like an informative prior in Bayesian analysis \citep{hollmann2025tabpfn}. For example, pretraining may lead a model to expect life satisfaction to rise little by little as social support increases. When the training set has only a few participants, their ratings often contain chance ups and downs. If satisfaction does rise gradually with support, the expectation helps the model look past these chance fluctuations and make stable predictions. The same expectation can mislead the model when the relationship in the current study differs from the relationships common in pretraining. Suppose satisfaction stays flat and jumps sharply only after support crosses a threshold. With a small training set, the model may still predict a gradual rise and miss the jump. A larger sample supplies more evidence about the jump and pulls predictions toward it. Flexible conventional models such as random forests have no such prior and must find the shape of the relationship in the current sample alone. This prior therefore helps most when samples are small and the study’s relationship resembles those common in pretraining.

Tabular foundation models differ in their pretraining data, in the part of the training set each prediction draws on, and in the form of their output. TabPFN \citep{hollmann2023tabpfn,hollmann2025tabpfn} and TabFM \citep{TabFM} are pretrained on synthetic tables. These tables are generated by simulating variables that influence one another, with varying functional forms and noise levels \citep{qu2025tabicl}. TabDPT is pretrained on real-world datasets \citep{ma2025tabdpt}. TabPFN and TabFM let each new participant draw on the whole training set \citep{hollmann2025tabpfn,TabFM}. TabDPT first retrieves the participants in the training set most similar to each new participant and uses only those participants to make its prediction \citep{ma2025tabdpt}. For a continuous outcome such as life satisfaction, TabPFN outputs a full predictive distribution for each new participant. The mean, the median, or a prediction interval can be extracted from this distribution. TabDPT and TabFM return point predictions. For a categorical outcome, all three models return a predicted probability for each category. If life satisfaction were recorded as satisfied or dissatisfied, each new participant would receive a probability of being satisfied. Because of these differences, the same data can yield different predictions across models, and researchers can compare several models on a test set from the current study.

Early applications support the use of TabPFN in psychological and behavioral research with little study-specific hyperparameter tuning. In general machine-learning benchmarks, TabPFN performs well with its default settings, so hyperparameters need not be selected through cross-validation on a small sample \citep{hollmann2025tabpfn}. In psychological and behavioral studies, without study-specific hyperparameter tuning, TabPFN with default settings has matched or outperformed conventional models in predicting momentary emotional states \citep{wang2026emotions,alsaad2025emotionality}, depressive symptoms and mental health \citep{li2026charls,arini2026depression}, responses to mindfulness treatment \citep{ahn2026mindfulness}, academic achievement \citep{yin2026achievement}, and perceptions of neighborhood walkability \citep{liang2026walkability}. 

\subsection*{Large language models}

\begin{figure*}[!t]
\centering
\includegraphics[width=0.9\textwidth]{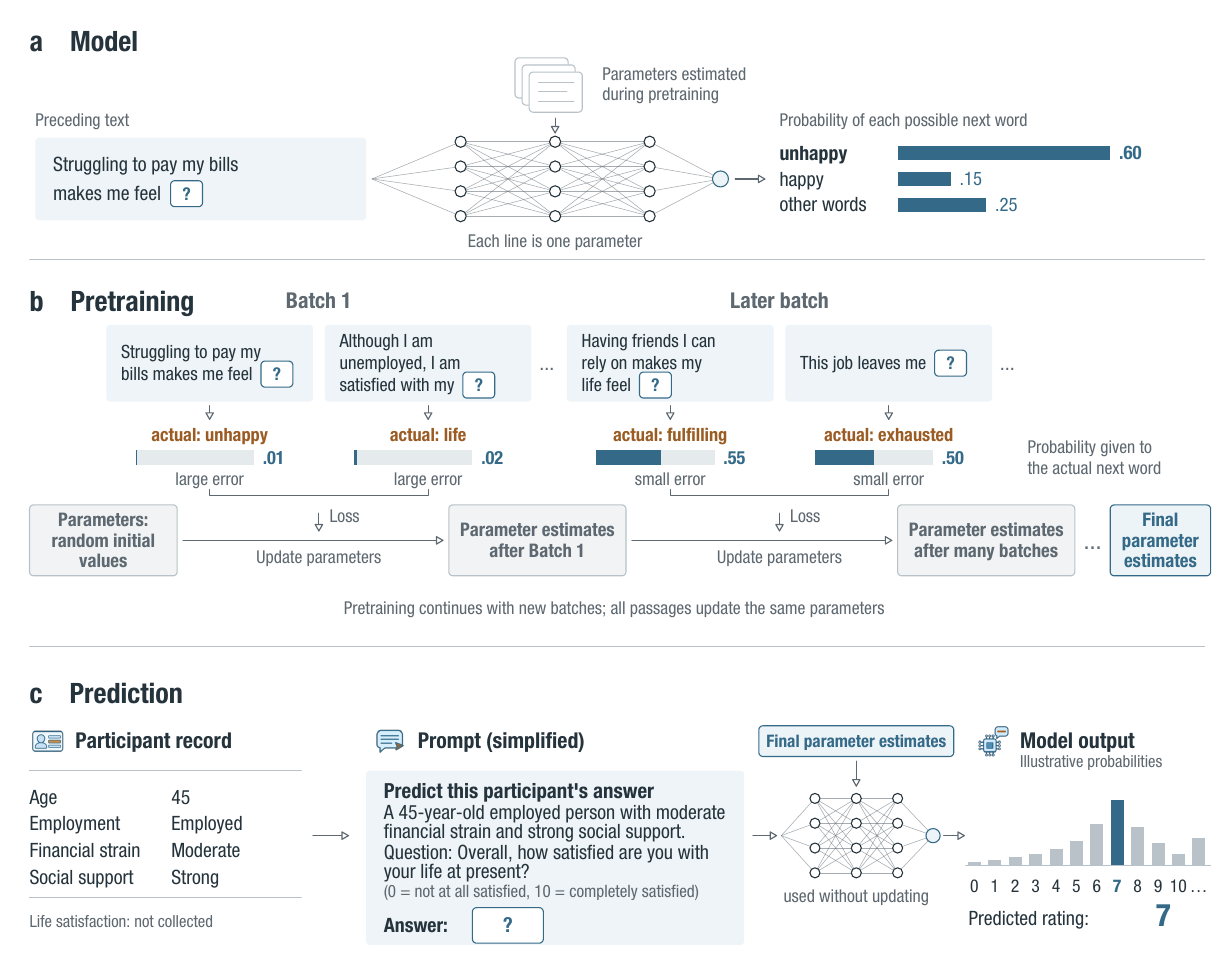}
\caption{\textbf{How an LLM produces a zero-shot prediction.} \textbf{a}. An LLM takes the preceding text as input and gives a probability to every possible next word, using parameters estimated during pretraining. \textbf{b}. During pretraining, the model predicts the next word in each passage, and repeated parameter updates make the actual next word more probable. \textbf{c}. During prediction, the parameters stay unchanged while the model assigns probabilities to the possible ratings for the described participant, and the most probable rating (7) becomes the prediction. All sentences and probabilities are illustrative, and the prompt is simplified.}
\label{fig:llm}
\end{figure*}

Language foundation models are neural networks pretrained on large collections of text for use across a range of language tasks. Some, such as BERT, produce numerical representations of text that can serve as predictors in other models \citep{devlin2019bert}. Others are generative large language models (LLMs), which produce text (Figure~\ref{fig:llm}a). LLMs are currently the main language foundation models used to predict human responses, and we use them to illustrate the mechanisms and uses of language foundation models. Conversational systems such as ChatGPT and Gemini build on LLMs with additional training to follow instructions. Like tabular foundation models, LLMs can predict with their parameters unchanged or fine-tuned. Unlike tabular foundation models, they can predict a participant’s response without any human data on that item. The participant’s characteristics and the item are described in text, and the model predicts the response. This setting is called zero-shot learning.

During pretraining, an LLM reads large amounts of text and repeatedly predicts each token from the preceding text (Figure~\ref{fig:llm}b). A token is the unit of text that the model reads and produces. It can be a whole word or a part of a longer word, and digits and punctuation marks are tokens as well\footnote{For instance, a common word such as “satisfied” is often a single token, and a rarer word such as “dissatisfaction” may be split into several.}. For example, in the sentence “The book lay open on the desk”, the words “The book lay open on the” are the input, and “desk” is the token to be predicted. The less probability the model assigns to this token, the larger the prediction error. The text supplies both the input and the correct answer, so existing text provides training examples without manual coding \citep{brown2020fewshot}. Across many passages, these prediction errors are used to update the model’s parameters. Pretraining text includes online discussions and published accounts of people’s experiences and views \citep{soldaini2024dolma}. Learning to predict these texts also gives the model information about how people describe and respond to their circumstances. For example, someone who describes difficulty paying their bills might also describe dissatisfaction with their life. When such expressions occur in many texts, references to financial difficulties can help the model predict the writer’s subsequent account of how they feel. When a prompt later describes a participant’s financial circumstances and asks about life satisfaction, these learned patterns influence the probabilities the model gives to possible responses \citep{argyle2023many}.

A zero-shot prediction uses the patterns learned during pretraining to predict a participant’s response without examples of responses on the outcome variable (Figure~\ref{fig:llm}c). A prompt for predicting life satisfaction describes the participant’s age, employment status, financial strain, and social support. The prompt ends with the question “Overall, how satisfied are you with your life at present?” and the response scale from 0 (not at all satisfied) to 10 (completely satisfied). The model divides the prompt into tokens, and each token is converted into a list of numbers called an embedding\footnote{Embedding can be understood as a location in a semantic space. Words with related meanings, such as “happy” and “content”, receive similar embeddings. The model also uses positional information to distinguish word order. For instance, “Dog bites man” and “Man bites dog” contain the same words but describe different relationships.}. The embeddings then pass through successive layers, in which attention combines information from different parts of the prompt. For example, when processing the life-satisfaction question, the model can draw on the earlier descriptions of financial strain and social support. Attention assigns different weights to information from these earlier tokens, allowing some parts of the description to contribute more than others. These attention weights are calculated anew for each prompt, and the pretrained parameters used to calculate them remain unchanged \citep{vaswani2017attention}.

After processing the prompt, the model gives a probability to every possible next token. For example, the prompt ends with “Answer:”, the model might continue with “6”, which gives a predicted life-satisfaction score of 6. The prediction can then be either the most probable rating (a modal prediction) or the probability-weighted mean. For example, if the model probabilities are .20, .50, and .30 for ratings of 5, 6, and 7, with zero probability assigned to the other ratings, the most probable rating is 6, whereas the weighted mean is $5 \times .20 + 6 \times .50 + 7 \times .30 = 6.1$. For a categorical outcome, the probabilities of responses such as “Yes” and “No” give the predicted probability of each category. The same generation process can also produce other forms of response such as open-ended responses \citep{argyle2023many} and choices across successive trials of an experimental task \citep{binz2025centaur}. 

When human data on the outcome are available, a few participants' characteristics and responses (such as their life-satisfaction ratings) can be written into the prompt as examples, also called shots. This setting is called few-shot learning. This is the same in-context learning described for tabular foundation models, but the examples written as text. The examples do not change the parameter estimates, but affect the prediction through the attention computations described above \citep{brown2020fewshot}. Alternatively, fine-tuning continues to train the model’s parameters on actual responses from the current study or from other social-science studies \citep{kolluri2025socrates}.

In existing research, LLMs predict responses that were not collected from information already available about participants. Their accuracy rises as this information bears more closely on the outcome. Demographic information alone allows models to recover some political attitudes and their associations with demographic characteristics \citep{argyle2023many}. At the individual level, however, demographics explain a small share of variation in responses \citep{hu2024persona}. For climate attitudes and behavior, for instance, zero-shot predictions from three LLMs have a mean absolute error about 1.07 times that of OLS and LASSO models fitted to participants’ responses with the same predictors \citep{li2026realism}. Relevant previous opinions add information about individual differences beyond demographic characteristics, and they improve predictions of the same respondents’ responses to other items \citep{hwang2023opinions,kim2023surveys}. Interview accounts of participants’ lives likewise predict withheld survey responses more accurately than demographic profiles alone \citep{park2026selfreports}. Personality scores that models infer from participants’ open-ended narratives and video-diary transcripts correspond with participants’ questionnaire self-reports \citep{wright2026personality}. The value of an LLM for predicting responses therefore depends on how closely the supplied information relates to the outcome.

\begin{table*}[!t]
\centering
\caption{Prediction with each model family, from inputs to outputs.}
\label{tab:model_families}
\small
\setlength{\tabcolsep}{4pt}
\renewcommand{\arraystretch}{1.1}
\begin{tabularx}{\textwidth}{@{}
>{\raggedright\arraybackslash}p{0.15\textwidth}
>{\raggedright\arraybackslash}X
>{\raggedright\arraybackslash}X
>{\raggedright\arraybackslash}X
>{\raggedright\arraybackslash}X@{}}
\toprule
&
\textbf{Statistical models} \newline \textit{e.g., OLS, LASSO, logistic regression}
&
\textbf{Conventional machine-learning models} \newline \textit{e.g., RF, XGBoost, LightGBM}
&
\textbf{Tabular foundation models} \newline \textit{e.g., TabPFN, TabDPT, TabFM}
&
\textbf{Large language models} \newline \textit{e.g., GPT, Gemini, DeepSeek}
\\
\midrule

\multicolumn{5}{@{}l}{\textbf{Inputs}} \\
Structured participant information
& Direct input\textsuperscript{\dag}
& Direct input\textsuperscript{\dag}
& Direct input\textsuperscript{\dag}
& Written as text\textsuperscript{\dag}
\\
\addlinespace[3pt]
Unstructured participant information (text)
& After conversion to numerical predictors
& After conversion to numerical predictors
& Text fields in some models (e.g., TabSTAR)
& Direct input
\\
\addlinespace[3pt]
Item wording and variable names
& Not used
& Not used
& Column and outcome names in some models (e.g., TabSTAR); human data on the outcome variable still required
& Used; new or reworded items can be predicted
\\
\addlinespace[3pt]
Human data on the outcome variable
& Required\textsuperscript{\dag}
& Required\textsuperscript{\dag}
& Required, as a training set supplied as input\textsuperscript{\dag}
& None for zero-shot learning\textsuperscript{\dag}; examples for few-shot learning; a training set for fine-tuning
\\
\midrule

\multicolumn{5}{@{}l}{\textbf{From inputs to predictions}} \\
Source of predictive relationships
& Predictor-outcome pairs in the current study\textsuperscript{\dag}
& Predictor-outcome pairs in the current study\textsuperscript{\dag}
& Prior from pretraining, combined with current predictor-outcome pairs\textsuperscript{\dag}
& Patterns learned from pretraining text\textsuperscript{\dag}, with optional examples or fine-tuning
\\
\addlinespace[3pt]
Adapting to the study
& Coefficients estimated; penalty strength chosen for penalized models\textsuperscript{\dag}
& Model fitted; hyperparameters default or tuned\textsuperscript{\dag}
& Parameters not updated during in-context learning, with the training set as input\textsuperscript{\dag}; input and computation settings chosen (Table~\ref{tab:tabular_model_settings}); fine-tuning available in some models
& Parameters not updated in zero-shot or few-shot learning\textsuperscript{\dag}; prompt and generation settings chosen (Table~\ref{tab:language_model_settings}); fine-tuning optional
\\
\midrule

\multicolumn{5}{@{}l}{\textbf{Outputs}} \\
Predictions
& Point predictions\textsuperscript{\dag}; category probabilities\textsuperscript{\dag}
& Point predictions\textsuperscript{\dag}; category probabilities\textsuperscript{\dag}
& Predictive distribution (e.g., TabPFN) or point predictions\textsuperscript{\dag}; category probabilities\textsuperscript{\dag}
& Generated responses\textsuperscript{\dag}; probabilities over response options
\\
\addlinespace[3pt]
Interpreting predictors
& Coefficients and their confidence intervals
& Permutation importance, SHAP
& Permutation importance, SHAP
& Changes in predictions when participant descriptions are varied
\\
\midrule

\multicolumn{5}{@{}l}{\textbf{What each family offers}} \\
Potential advantages
& Few coefficients to estimate, which helps stabilize predictions when data are limited; coefficients can be interpreted directly
& Nonlinear relationships and interactions captured directly from the data
& Competitive prediction with small samples\textsuperscript{\dag}; little study-specific hyperparameter tuning\textsuperscript{\dag}
& Use of the meaning of items and participants’ text; initial predictions without human data on the outcome variable\textsuperscript{\dag}
\\
\bottomrule
\end{tabularx}

\vspace{3pt}
\begin{minipage}{\textwidth}
\footnotesize
\textit{Note.} TabSTAR: \textcite{arazi2025tabstar}. \textsuperscript{\dag}Used in the model comparison reported below.
\end{minipage}
\end{table*}

\section*{Running foundation models}

\subsection*{Obtaining foundation models}

Foundation models can be run on local hardware or accessed through an application programming interface (API) from a service provider that hosts them. The available options depend first on whether the model parameters are publicly available. Tabular foundation models, such as TabPFN, TabDPT, and TabFM, are typically downloaded and run locally \citep[][Supplementary Table~\ref{tab:si_hardware}]{hollmann2025tabpfn,ma2025tabdpt,TabFM}. TabPFN also offers a hosted service, which returns predictions for submitted data without local computation and includes free usage allowances for research \citep{priorlabs2026client}. Commercial LLMs such as GPT, Claude, and Gemini have parameters that are not publicly released and require API access for programmatic use. Open-weight models, such as DeepSeek and Meta’s Llama models, have publicly released parameters (weights) and can also be run locally \citep{deepseekai2026deepseekv4,grattafiori2024llama3}. 

Data-access requirements also shape this choice. When participant data must remain within the institution, a model deployed on institutional hardware meets this requirement. When external processing is permitted, the choice involves a trade-off between fees and computing resources. APIs for LLMs charge by token on the provider’s hardware. Local execution incurs no API fees but requires sufficient memory and processing capacity. With DeepSeek, for example, predicting one rating for each of several hundred participants through the official API, without reasoning mode (in which the model generates reasoning before its response), can cost only a few cents \citep{deepseek2026pricing}. Running its large open-weight models locally, however, requires data-center-class GPUs, whereas personal computers generally accommodate much smaller models (Supplementary Table~\ref{tab:si_hardware}). For instructions and accompanying code for downloading, loading, and running open-weight LLMs, see \citet{hussain2024tutorial}.

\subsection*{Running tabular foundation models}

Tabular foundation models fit into the existing workflow for conventional models. Like those models, they take a table of predictors and the participants’ responses as input. Many tabular foundation models, such as TabPFN, TabDPT, and TabFM, follow the scikit-learn interface \citep{hollmann2025tabpfn,ma2025tabdpt,TabFM}. The \texttt{fit} call receives the predictors and responses of the training set, and the \texttt{predict} call receives the predictors of the new participants. Code that fits a random forest can therefore run a tabular foundation model once the model object is replaced. Supplementary Note~S1 gives example code. The tools used to evaluate and interpret conventional models apply to tabular foundation models as well. Table~\ref{tab:tabular_model_settings} summarizes these and other configuration choices.

Tabular foundation models also require less preprocessing than conventional models. Conventional models often require imputing missing values, recoding categorical predictors as dummy variables, and standardizing numerical predictors. TabPFN and TabFM perform these steps inside the model \citep{hollmann2025tabpfn,TabFM}. TabDPT handles missing values internally but requires categorical predictors in numerical form \citep{ma2025tabdpt}. TabPFN and TabFM identify categorical predictors from the data, but integer codes, such as employment status coded from 1 to 4, may be read as ordered numbers. These columns should therefore be set to a categorical data type before the predictor table is passed to the model.

% Tabular model parameter choices
\begin{table*}[!t]
\centering
\caption{Choices when using tabular foundation models to predict human responses.}
\label{tab:tabular_model_settings}
\small
\setlength{\tabcolsep}{4pt}
\renewcommand{\arraystretch}{1}
\begin{tabularx}{\textwidth}{@{}
>{\raggedright\arraybackslash}p{0.16\textwidth}
>{\raggedright\arraybackslash}p{0.29\textwidth}
>{\raggedright\arraybackslash}X@{}}
\toprule
\textbf{Setting} & \textbf{Options to compare} & \textbf{Findings from existing research} \\
\midrule
\multicolumn{3}{@{}l}{\textbf{Model}} \\
Model selection
& TabPFN\newline TabICL\newline TabDPT\newline TabSTAR\newline \ldots
& Relative accuracy varies with the data. TabICL offers efficient prediction on larger tables with categorical outcomes \parencite{qu2025tabicl}. With text fields, TabSTAR's advantage for categorical outcomes does not extend to continuous outcomes \parencite{arazi2025tabstar}.
\\
\midrule
\multicolumn{3}{@{}l}{\textbf{Input}} \\
Variable encoding and transformation
& Model-default processing\newline Declared categorical columns\newline Dummy coding (one-hot encoding)\newline Power or quantile transformations
& Encoding and numerical transformations affect predictions. Alternative preprocessing configurations can be selected or combined using accuracy on a validation set \parencite{hollmann2025tabpfn}.
\\
\addlinespace[3pt]
Textual information
& Numerical and categorical codes only\newline Column names and value descriptions\newline Free-text fields
& For models that take text as input, encoding column names together with values outperforms encoding values alone; adding an overall dataset description provides no measurable gain \parencite{arazi2025tabstar}.
\\
\addlinespace[3pt]
Selection from the training set
& Whole training set\newline Randomly sampled participants\newline Similar participants retrieved for each prediction
& Retrieval can outperform random sampling for categorical and continuous outcomes \parencite{ma2025tabdpt}. Local retrieval also improves prediction of categorical outcomes when relationships are locally complex \parencite{thomas2024retrieval}.
\\
\addlinespace[3pt]
Number of participants in the training set
& Fewer participants\newline More participants\newline All available participants
& More participants in the training set can improve prediction at greater computational cost \parencite{ma2025tabdpt}. More is not always better: fewer similar participants can outperform the whole training set when relationships are locally complex \parencite{thomas2024retrieval}.
\\
\midrule
\multicolumn{3}{@{}l}{\textbf{Computation}} \\
Ensembling
& Single configuration\newline Combined preprocessing and predictor orderings\newline Validation-based selection and weighting
& Selecting and weighting configurations using a validation set can improve on default ensemble predictions \parencite{hollmann2025tabpfn}.
\\
\addlinespace[3pt]
Fine-tuning
& Prediction from the training set as input only\newline Parameter updates using participants' responses
& Fine-tuning with participants retrieved from the training set can further improve prediction of categorical outcomes beyond retrieval alone \parencite{thomas2024retrieval}.
\\
\midrule
\multicolumn{3}{@{}l}{\textbf{Output}} \\
Continuous-outcome summary
& Predictive mean\newline Predictive median\newline Quantiles or prediction intervals\newline Full predictive distribution
& When choosing a point prediction from a predictive distribution, its mean minimizes expected squared error and its median minimizes expected absolute error under that distribution. Quantiles allow different costs for over- and underprediction. The default output can be retained, or another summary can be selected according to the errors that matter most for the study \parencite{gneiting2011forecasts}.
\\
\addlinespace[3pt]
Categorical-outcome output
& Category probabilities\newline Most probable category\newline Categories based on a chosen threshold
& Lowering a binary decision threshold assigns more participants to the focal category, raising sensitivity at the cost of specificity. Threshold selection can improve the chosen accuracy measure without changing predicted probabilities \parencite{sklearnThreshold}.
\\
\bottomrule
\end{tabularx}

\vspace{4pt}
\begin{minipage}{\textwidth}
\scriptsize
\textit{Note.} Available options vary across models. Relevant settings can be compared on a validation set (participants set aside from the training set for this comparison), guided by prediction goals and computational budget. The output principles also apply to other predictive models.
\end{minipage}
\end{table*}

\subsection*{Running large language models}

Predictions from LLMs can be organized around a common prompt template, which inserts each participant’s information into the same instructions and question. The task instructions specify whose response the model should predict and how it should report that prediction. For life satisfaction, the template might ask the model to predict the described participant’s response and return a single rating from 0 to 10. Shared instructions can be placed in a system prompt, and the participant’s information, the question, and the response scale can be included in a user message. Supplementary Note~S2 gives example code for calling LLMs through an API.

Constructing the template is part of the prediction procedure, because the prompt determines whose perspective the model adopts and how the participant is described. The prompt can instruct the model to predict a participant’s response as an outside observer or to respond as that participant, and the observer perspective was more accurate in some comparisons \citep{chen2024prediction,wedgwood2026prediction}. Presenting participant information as structured attributes or as a narrative also changes the model's portrayal of demographic groups \citep{lutz2025prompt}. Even when the participant information is unchanged, item wording \citep{tjuatja2024biases}, response-option order \citep{dominguezolmedo2024survey}, and formatting \citep{sclar2024formatting} alter the responses. Candidate templates and few-shot examples can therefore be compared against human responses, a process similar to hyperparameter tuning in machine-learning models. Because the best-performing prompt varies across outcomes and models, this comparison should be made for the prediction task at hand \citep{zheng2024personas,sclar2024formatting}.

After selecting the template, researchers can establish a consistent rule for converting model output into a prediction. For questionnaire ratings, restricting the output to the allowed response options provides directly usable scores. In a large comparison, restricted output yielded the closest agreement with respondents’ actual responses at both the individual and subgroup levels \citep{ahnert2026survey}. When the interface returns probabilities for the candidate ratings, the prediction can be the most probable rating or the probability-weighted mean. When probabilities are unavailable, repeating requests with a high temperature\footnote{Temperature is a generation setting that controls how much randomness enters the choice of each token. A temperature of zero makes the model choose the most probable token, and higher temperatures make less probable tokens more likely to be chosen.} also yields a sample of ratings for the same participant. The mean of these ratings approximates the expected rating under the chosen generation settings \citep{abdurahman2025primer}, although this practice increases the cost.

Some models can also generate reasoning before the response when prompted or through a built-in reasoning mode. Reasoning has brought simulated choices closer to human choices in some studies \citep{goli2024preferences}, but its benefit for prediction has not been consistent \citep{ahnert2026survey} and it adds processing time. This option can be evaluated alongside the prompt and output settings. Reporting the complete template, examples, generation settings, and the rule for converting output into predictions makes the resulting procedure reproducible. Table~\ref{tab:language_model_settings} summarizes these choices and their implications.

% Language model parameter choices
\begin{table*}[!t]
\centering
\caption{Choices when using LLMs to predict human responses.}
\label{tab:language_model_settings}

\small
\setlength{\tabcolsep}{4pt}
\renewcommand{\arraystretch}{0.94}

\begin{tabularx}{\textwidth}{
    @{}
    >{\raggedright\arraybackslash}p{0.1\textwidth}
    >{\raggedright\arraybackslash}p{0.3\textwidth}
    >{\raggedright\arraybackslash}X
    @{}
}
\toprule
\textbf{Setting}
&
\textbf{Options to compare}
&
\textbf{Findings from existing research}
\\
\midrule

\multicolumn{3}{@{}l}{\textbf{Model}}\\
\addlinespace[2pt]

Model selection
&
Models from different providers (e.g., GPT, Gemini, DeepSeek)\newline
Different model sizes\newline
Different model versions
&
Larger models tend to be more robust to prompt perturbations
\parencite{rupprecht2025perturbations}, but do not necessarily
match group opinions more accurately \parencite{lutz2025prompt}.
\\
\midrule

\multicolumn{3}{@{}l}{\textbf{Input}}\\
\addlinespace[2pt]

Response perspective
&
Predict as an outside observer\newline
Respond as the participant\newline
Use an interview-style exchange
&
Third-person forecasting can match group opinions better than
role-playing \parencite{wedgwood2026prediction}.
Interview-style prompts can improve group-level alignment
and reduce stereotypical descriptions \parencite{lutz2025prompt}.
\\
\addlinespace[2pt]

Participant information
&
Demographic characteristics\newline
Previous responses\newline
Personal narratives or interviews\newline
Combinations of these sources
&
Demographic information provides limited gains in individual
prediction \parencite{hu2024persona}.
Relevant previous responses improve predictions of other responses
\parencite{hwang2023opinions}, and personal interviews provide
predictive information beyond demographics
\parencite{park2026selfreports}.
\\
\addlinespace[2pt]

Identity cues
&
Explicit identity labels\newline
Identity-coded names
&
Name-based prompts can improve portrayals of some groups,
although the gains differ across groups
\parencite{wang2025flattening}.
\\
\addlinespace[2pt]

Item wording
&
Original wording\newline
Meaning-preserving paraphrases
&
Even closely matched paraphrases can change model responses
\parencite{rupprecht2025perturbations}.
Models do not always respond to wording changes as humans do
\parencite{tjuatja2024biases}.
\\
\addlinespace[2pt]

Response-option presentation
&
Original order\newline
Reversed or randomized order\newline
Letter labels\newline
Numeric labels\newline
Full response-option text
&
Models may favor options presented last
\parencite{rupprecht2025perturbations}
or options carrying particular labels
\parencite{dominguezolmedo2024survey}.
\\
\addlinespace[2pt]

Prompt formatting
&
Different separators\newline
Different spacing or indentation\newline
Different capitalization
&
In general language tasks, formatting can change accuracy,
and the best format for one model may not transfer to another
\parencite{sclar2024formatting}.
\\
\addlinespace[2pt]

Few-shot examples
&
Different numbers of examples\newline
Randomly selected examples\newline
Examples from similar participants\newline
Different example orders
&
Responses from similar participants can improve
individual prediction \parencite{li2026realism}.
In text-classification tasks, changing example order alone
can change accuracy \parencite{lu2022ordered}.
\\
\addlinespace[2pt]

Items per request
&
Submit each item independently\newline
Submit multiple items together\newline
Submit items sequentially in one conversation
&
Submitting items together can reduce computational cost
and improve the match to group response distributions,
with generally smaller effects on individual accuracy
\parencite{kreutner2026qstn}.
\\
\midrule

\multicolumn{3}{@{}l}{\textbf{Generation}}\\
\addlinespace[2pt]

Temperature and candidate-token range
&
Zero temperature\newline
Model-default temperature\newline
Higher temperature\newline
Different \texttt{top\_p} values\newline
Different \texttt{top\_k} values
&
Lower temperatures tend to improve individual predictions
\parencite{ahnert2026survey}; higher temperatures can increase diversity
\parencite{wang2025flattening} and improve group-level distributions
\parencite{abels2026personas}.
\texttt{top\_p} and \texttt{top\_k} limit candidate tokens by cumulative
probability and count, respectively \parencite{coqueret2026randomness}.
\\
\addlinespace[2pt]

Reasoning
&
Respond directly\newline
Explain before responding\newline
Enable reasoning mode\newline
Adjust reasoning effort
&
Reasoning does not consistently improve survey-response prediction
\parencite{ahnert2026survey}.
Asking models to explain their decisions can partly narrow
the gap between model and human intertemporal preferences
\parencite{goli2024preferences}.
\\
\midrule

\multicolumn{3}{@{}l}{\textbf{Output}}\\
\addlinespace[2pt]

Response format
&
Free text\newline
Rating or response option only\newline
JSON format\newline
Generation restricted to valid options
&
Restricting generation to valid options is effective and
computationally efficient for survey-response prediction
\parencite{ahnert2026survey}.
In general reasoning tasks, strict format constraints can
reduce accuracy \parencite{tam2024format}.
\\
\addlinespace[2pt]

Response extraction
&
Generated response\newline
Candidate-response token probabilities\newline
Explicitly reported probabilities
&
Explicitly reported option probabilities can match population
response distributions better than token probabilities
\parencite{meister2025distributional}
and can provide better individual-level probability calibration
\parencite{ahnert2026survey}.
\\
\addlinespace[2pt]

Repeated generation and aggregation
&
Single generation\newline
Mean across repetitions\newline
Median across repetitions\newline
Mode across repetitions
&
Aggregating across repetitions can improve output consistency in
annotation tasks; this benefit is distinct from improved
accuracy in predicting individual responses
\parencite{coqueret2026randomness}.
\\

\bottomrule
\end{tabularx}

\vspace{4pt}
\begin{minipage}{\textwidth}
\scriptsize
\textit{Note.}
Comparing settings typically requires additional model calls.
The settings most relevant to the
research goals and budget can be prioritized and first compared on a small subset of participants with data on the outcome variable.
\end{minipage}

\end{table*}

\section*{Comparing model families on structured participant information}

This section focuses on structured participant information. We compare the four model families on the same participants, predictors, and outcomes. We first analyze whether tabular foundation models predict better than conventional models once human data on the outcome are available, especially in small samples. We then explore how well LLMs predict with no such data at all, and how many participants a conventional model needs to match them.

\subsection*{Data and procedure}

We compiled ten datasets from nine large-scale studies on mental health \citep{kaveladze2026depression}, emotions and well-being \citep{coles2026gratitude}, vaccination intentions \citep{allen2024vaccine}, climate and pro-environmental attitudes and action \citep{vlasceanu2024climate,voelkel2026climate,goldwert2026advocacy,sinclair2025climate}, public-policy preferences \citep{broockman2024messages}, and democratic attitudes \citep{voelkel2024democracy}. We analyzed participants in control conditions (22,622 US participants with data on at least one outcome) so that all models were evaluated on predictive relationships unaffected by experimental treatments. Each outcome was analyzed separately. The comparison covered 33 continuous outcomes (rating-scale and composite scores) and eight binary outcomes (support-oppose responses and behavioral indicators), and all methods used the same predictors within each outcome. For each outcome, participants with data on that outcome were randomly split into a training set and a fixed test set in an 80-to-20 ratio. From each training set, we drew 30 random replicates with smaller subsamples nested within larger ones\footnote{For binary outcomes, subsamples were drawn so that the proportions of the two categories were close to those in the training set, and every subsample contained at least five participants in each category.}. Sample sizes were 25, 50, 100, 150, 200, 250, 300, 400, and 500 participants where available, plus the whole training set (“All” in the figures; 423 to 4,722 participants, median 968). All methods that used a training set shared the same subsamples, and all models were evaluated on the same test set.

Among the models that used a training set, statistical models included OLS and LASSO for continuous outcomes and logistic and L1-penalized logistic regression for binary outcomes. Conventional machine-learning models were random forest, XGBoost, and LightGBM. Within each subsample, five-fold cross-validation selected the penalty strengths for the penalized regressions and the hyperparameters for the conventional machine-learning models, and each model was then fitted to that subsample with the selected settings. Tabular foundation models were TabPFN \citep{hollmann2025tabpfn,ahn2026mindfulness,liang2026walkability}, TabDPT \citep{ma2025tabdpt}, and TabFM \citep{TabFM}. All three tabular foundation models ran with their default settings.

For LLMs, we compared GPT-5.6-Luna (hereafter GPT), Gemini-3.6-Flash (hereafter Gemini), and DeepSeek-V4-Flash (hereafter DeepSeek) in zero-shot and few-shot learning. We called each model five times per participant in the test set with the same prompt and settings and scored each repetition separately. Generated responses were converted to outcome values according to the original studies’ scoring rules, and prediction errors were averaged across the five repetitions. For binary outcomes, predictions from LLMs were classified by the selected response option, whereas predicted probabilities from conventional models and tabular foundation models were converted to categories using the base rate of the focal category in the corresponding subsample as the threshold. For few-shot learning, prompts included 5, 10, or 25 participants from the 25-participant subsample of the first replicate, with their responses, as examples, and the 5 and 10 examples were the participants most similar to the participant being predicted. For comparison, we also report the errors of the other model families given these 25 participants. Study and variable descriptions, prompts, model versions, and implementation details are reported in Supplementary Table~\ref{tab:si_studies} and Supplementary Note~S3.

\subsection*{Measuring predictive accuracy}

For continuous outcomes, we measured predictive accuracy using mean absolute error (MAE), the average absolute difference between predicted and actual responses, expressed as a percentage of the outcome's scale range so that errors can be compared across outcomes with different ranges. For binary outcomes, we used the balanced error rate, which equals \(100\times(1-\text{balanced accuracy})\) and weights errors equally across the two categories. We report it instead of balanced accuracy so that lower values indicate better prediction for both outcome types. We averaged errors across subsamples within each outcome, then across outcomes within each dataset, and finally across datasets so that each dataset contributed equally. We also included a baseline (or null) model \citep{rosenbusch2021supervised} that assigns every participant in the test set the corresponding subsample’s mean or median for continuous outcomes, or its majority category for binary outcomes. The latter yields a balanced error rate of 50\%.

To express the zero-shot accuracy of LLMs as a number of human participants, we identified for each outcome the smallest evaluated sample size at which a conventional model family’s mean error was no greater than the error of the LLM. Outcomes that a conventional family did not match at any evaluated sample size, including the whole training set, were treated as needing more than the whole training set when computing medians across outcomes.

\subsection*{Prediction with human data on the outcome}

\begin{figure*}[h]
\centering
\includegraphics[width=0.8\textwidth]{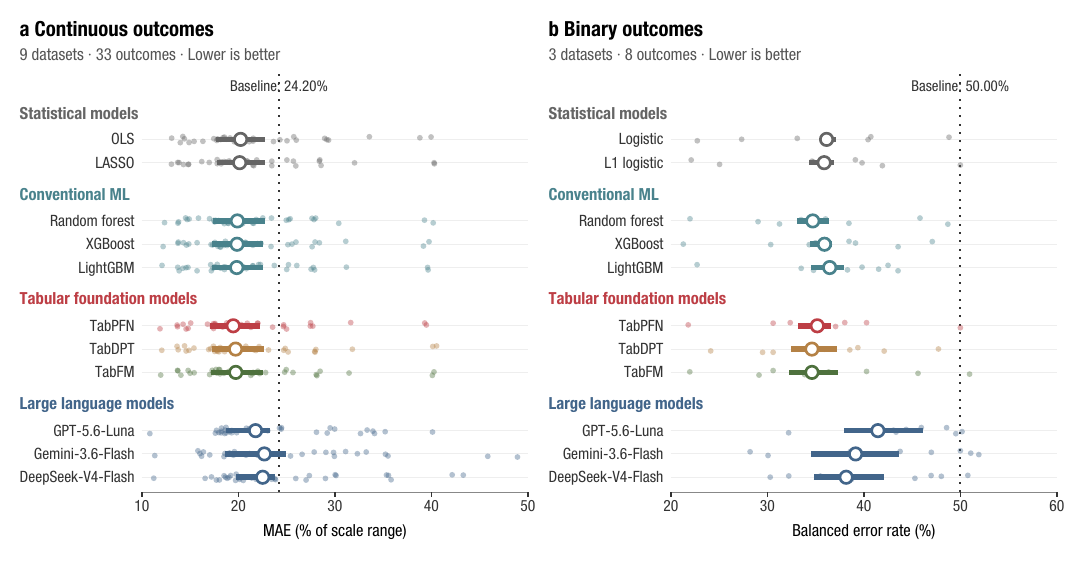}
\caption{Predictive accuracy across four model families. \textbf{a}. Continuous outcomes, evaluated by mean absolute error (MAE) as a percentage of the outcome scale range. \textbf{b}. Binary outcomes, evaluated by balanced error rate, calculated as $100 \times (1 - \text{balanced accuracy})$. Conventional models and tabular foundation models used the whole training set for each outcome. LLMs made zero-shot predictions without a training set. Lower values indicate better prediction in both panels. Faint dots represent individual outcomes, open circles indicate means across datasets, and thick horizontal segments show interquartile ranges of dataset means. Dotted lines show the baseline model, which assigns every participant in the test set the training-set median (a) or the majority category (b).}
\label{fig:fig_full_sample}
\end{figure*}

With the whole training set and default settings, the three tabular foundation models had higher predictive accuracy than both tuned conventional model families on both outcome types (Figure~\ref{fig:fig_full_sample}). For continuous outcomes (Figure~\ref{fig:fig_full_sample}a), their mean errors ranged from 19.46\% to 19.72\% of the scale range, compared with family averages of 19.85\% for conventional machine-learning models and 20.17\% for statistical models (the baseline model yielded 24.20\% and 25.04\% for median and mean, respectively). TabPFN had the lowest mean error and was 0.36 percentage points below the most accurate conventional model, LightGBM. On binary outcomes (Figure~\ref{fig:fig_full_sample}b), the tabular foundation models' mean balanced error rates were 34.61\% to 35.17\%, which were 0.5 to 1.4 percentage points below the conventional machine-learning (35.69\%) and statistical (36.01\%) family averages (the baseline model yielded 50\%). TabDPT (34.61\%) and TabFM (34.62\%) matched the most accurate conventional model, random forest (34.70\%), and TabPFN was slightly higher (35.17\%). Thus, with the whole training set, default tabular foundation models were competitive with tuned conventional models, with modest accuracy gains for some models and outcomes.

\begin{figure*}[h]
\centering
\includegraphics[width=0.8\textwidth]{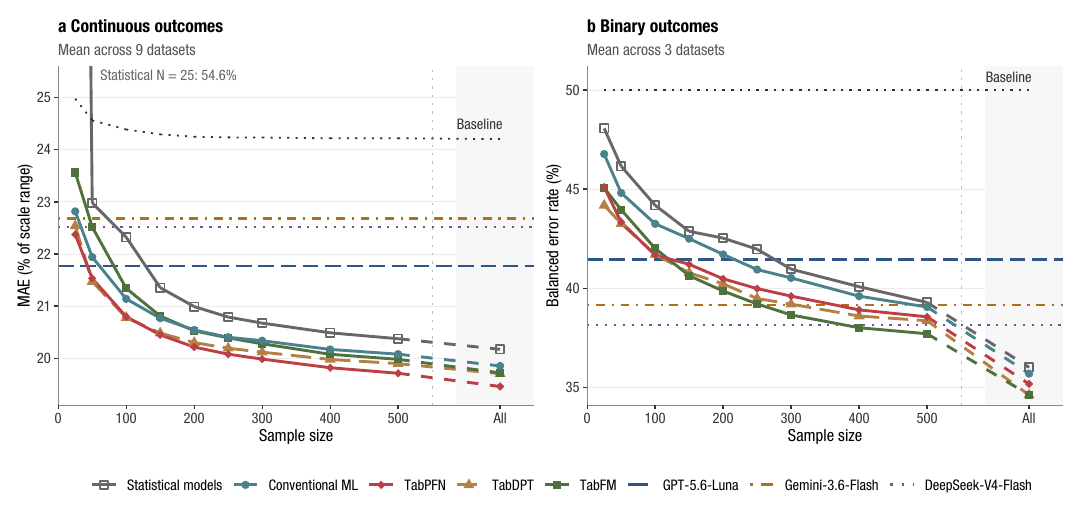}
\caption{\textbf{Predictive accuracy as a function of sample size}, where “All” denotes the whole training set for each outcome. \textbf{a}. Continuous outcomes evaluated using mean absolute error as a percentage of the outcome scale range. \textbf{b}. Binary outcomes evaluated using balanced error rate, calculated as $100 \times (1 - \text{balanced accuracy})$. Learning curves show mean error for statistical models, conventional machine-learning models, and tabular foundation models. Horizontal lines show zero-shot mean error for LLMs. The black dotted line shows the baseline model, which predicts the median of the same subsample (a) or the majority category (b).}
\label{fig:fig_learning_curve}
\end{figure*}

For continuous outcomes, TabPFN and TabDPT had higher predictive accuracy than either conventional family average across the evaluated sample sizes (Figure~\ref{fig:fig_learning_curve}a). Their mean errors were 0.15-0.47 percentage points below the conventional machine-learning average. TabFM’s advantage emerged as sample size increased, with higher error than the conventional machine-learning average at 25-150 participants, approximately equal at 200 participants and lower from 250 onward. The much larger gap relative to the statistical-model average at small sample sizes primarily reflected unstable OLS predictions. At 25 participants, the statistical-model average was 54.57\% of the scale range, whereas LASSO’s error was 23.25\%. Supplementary Figure~\ref{fig:si_individual} shows the curves of individual models and the sample sizes at which some models could not be fitted.

For binary outcomes, all three tabular foundation models had higher predictive accuracy than both conventional family averages at every evaluated sample size, with the largest gains in small samples (Figure~\ref{fig:fig_learning_curve}b). At 25 participants, their mean balanced error rates were 2.96 to 3.88 percentage points below the statistical-model average and 1.66 to 2.58 percentage points below the conventional machine-learning average, and smaller advantages persisted up to the whole training set.

\begin{figure*}[t]
\centering
\includegraphics[width=\textwidth]{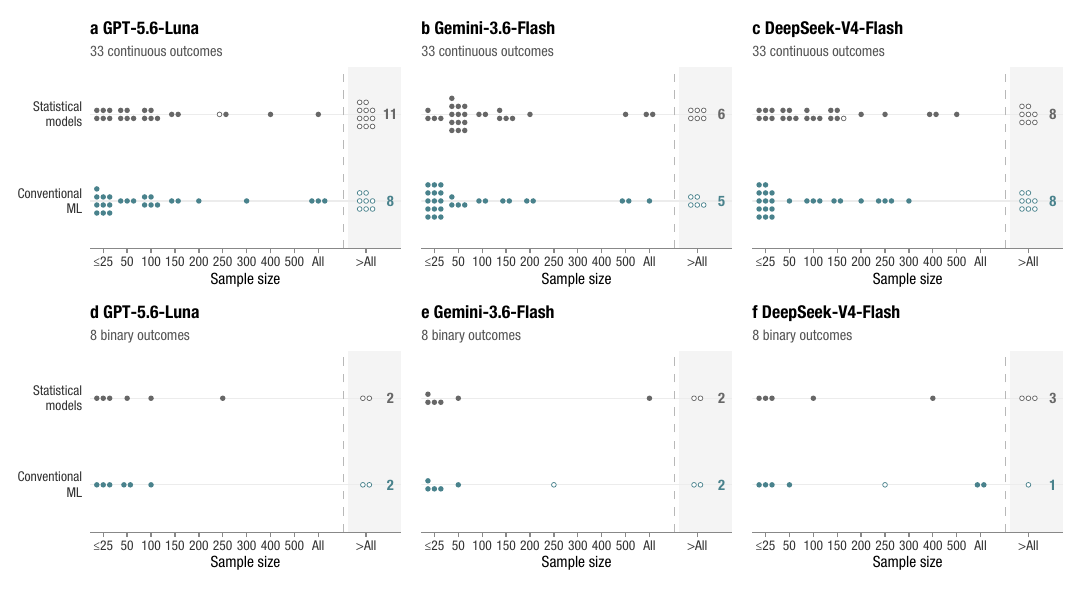}
\caption{\textbf{Smallest evaluated sample sizes matching the zero-shot accuracy of LLMs}. Each dot represents one outcome and shows the smallest evaluated sample size at which a conventional model family’s average error was no greater than the zero-shot reference. Outcomes never matched at any evaluated sample size, including the whole training set, appear in the shaded region, with their counts shown alongside. Open dots indicate higher error with the whole training set, including outcomes matched at an earlier sample size.}
\label{fig:fig_nstar}
\end{figure*}

\subsection*{Prediction without human data on the outcome}

Zero-shot predictions from LLMs, based on participant characteristics and item wording alone, were more accurate than the baseline model (Figure~\ref{fig:fig_full_sample}). For continuous outcomes, the three LLMs had mean errors of 21.77\% to 22.68\% of the scale range, which lay within 1.6 to 2.8 percentage points of the conventional family averages with the whole training set (Figure~\ref{fig:fig_full_sample}a). Among the LLMs, GPT had the lowest mean error on continuous outcomes and outperformed OLS fitted to the whole training set on 13 of the 33 outcomes, LASSO on 11, and each conventional machine-learning model on 8 or 9. For binary outcomes, the LLMs had mean balanced error rates of 38.16\% to 41.45\%, within 2.2 to 5.8 percentage points of the conventional family averages with the whole training set (Figure~\ref{fig:fig_full_sample}b).

The comparison favored zero-shot predictions from LLMs when the conventional models were fitted to small samples (Figure~\ref{fig:fig_learning_curve}). At a sample size of 25, for instance, all three LLMs had lower mean error than both conventional families on continuous outcomes (where conventional machine-learning and statistical averages were 22.82\% and 54.57\%) and on binary outcomes (46.77\% and 48.06\%). As the sample size grew, the mean errors of both conventional families fell below the zero-shot reference lines and overtook the most accurate LLM at about 150 participants for continuous outcomes. For binary outcomes, both families remained above the most accurate LLM through 500 participants and fell below it only with the whole training set.

Outcome-level comparisons showed that the sample size needed to first match zero-shot accuracy varied substantially (Figure~\ref{fig:fig_nstar}). For continuous outcomes, conventional machine-learning and statistical models needed median sample sizes of 100 and 150 participants to match or beat GPT, which was the most accurate LLM on continuous outcomes, and their family-average errors remained higher than GPT’s at every evaluated sample size on 24.2\% and 33.3\% of outcomes, respectively. For binary outcomes, conventional machine-learning and statistical models needed median sample sizes of 150 and 250 participants to match or beat DeepSeek, the most accurate LLM on binary outcomes, and they never matched DeepSeek across all evaluated sample sizes on 12.5\% and 37.5\% of outcomes.

In short, participant characteristics and item wording can support useful predictions before human data on the outcome are collected for model fitting. As such data become available, conventional models gain accuracy, although the sample size at which they first match zero-shot prediction differs markedly across outcomes.

\subsection*{Prediction with a few examples in the prompt}

\begin{figure*}[h]
\centering
\includegraphics[width=0.8\textwidth]{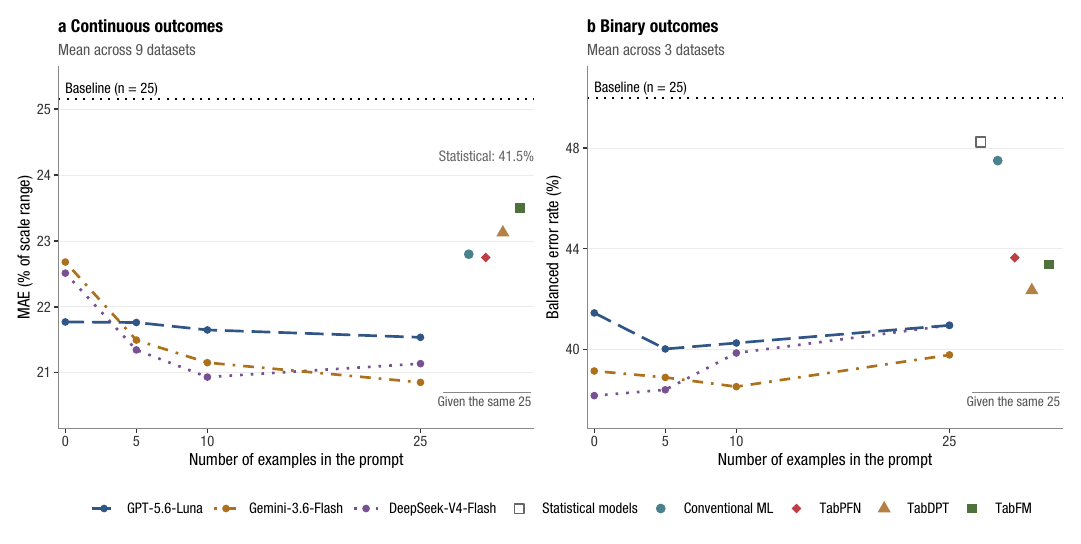}
\caption{\textbf{Predictive accuracy of LLMs with example responses in the prompt.} \textbf{a}. Continuous outcomes. \textbf{b}. Binary outcomes. Lines show mean error for LLMs with 0 (zero-shot), 5, 10, or 25 examples in the prompt. Points on the right show mean error for statistical models, conventional machine-learning models, and tabular foundation models given the same 25 participants. The statistical-model average for continuous outcomes (41.5\%) lies above the plotted range and is listed in panel a. The black dotted line shows the baseline model based on the same 25 participants.}
\label{fig:fig_fewshot}
\end{figure*}

Adding up to 25 examples to the prompt improved predictive accuracy on continuous outcomes, but not on binary outcomes (Figure~\ref{fig:fig_fewshot}). Unlike fine-tuning, adding these examples to the prompt leaves the LLM's parameters unchanged. For continuous outcomes, Gemini’s mean error fell from 22.68\% of the scale range without examples to 20.85\% with 25 examples, and DeepSeek’s fell from 22.51\% to 20.94\% with 10 examples and was 21.14\% with 25. GPT’s mean error was 21.77\% without examples and 21.54\% with 25 examples. For binary outcomes, no model improved steadily as examples were added. With 25 examples, the mean balanced error rates of Gemini and DeepSeek were higher than their zero-shot values (39.78\% versus 39.14\%, and 40.96\% versus 38.16\%), and GPT’s was 40.96\% compared with 41.45\% without examples.

LLMs with 25 examples in the prompt were more accurate than the other model families given the same 25 participants (Figure~\ref{fig:fig_fewshot}). For continuous outcomes, the three LLMs had mean errors of 20.85\% to 21.54\% with 25 examples, whereas conventional machine-learning and tabular foundation models had mean errors of 22.75\% to 23.50\%, and the statistical-model average was 41.49\%. For binary outcomes, the LLMs had mean balanced error rates of 39.78\% to 40.96\%, compared with 42.35\% to 48.26\% for the other model families. Much of this difference was already present without examples, because zero-shot errors were also lower than those of the other model families at 25 participants. The examples widened this gap for continuous outcomes, but not for binary outcomes.

Examples moved the overall level of the predictions closer to the actual responses but did little to distinguish between participants. For continuous outcomes, the gap between the mean predicted response and the mean actual response narrowed across the three LLMs, from 8.31-9.70\% of the scale range without examples to 6.68-6.85\% with 25 examples, whereas the mean correlation between predicted and actual responses changed little (.37-.39 without examples and .37-.40 with 25 examples). For binary outcomes, the LLMs assigned more participants to the majority category with 25 examples (77.21-79.06\%) than without examples (60.33-63.51\%). As a result, more participants in the majority category were classified correctly (83.00-84.15\%, up from 66.49-69.12\%) and fewer in the less common category (33.94-37.43\%, down from 50.61-56.79\%). A closer overall level made the predictions of continuous outcomes more accurate than without examples, whereas for binary outcomes it did not help identify which participants belonged to each category.

\section*{Practical guidance}

Table~\ref{tab:model_families} shows which model families can use each kind of information. We organize our practical guidance around three common research situations. The first involves predicting from unstructured information, the second involves predicting when human data on the outcome are available, and the third involves predicting when none are available.

\subsection*{Predicting from unstructured information}

Much of the information collected in psychological and behavioral studies is unstructured text, such as open-ended responses, interview transcripts, and personal narratives and diaries. When such material is available, we recommend using LLMs to predict responses to related questionnaire items and selecting the text most relevant to the responses being predicted. Unlike conventional models, which require converting text into numerical predictors and fitting a model to participants’ responses, LLMs can take the raw text and the item wording directly.

\subsection*{Predicting responses when human data are available}

Studies in which human data on the outcome variable are available match the setting of our empirical comparison. When the goal is prediction, tabular foundation models are a strong choice to include alongside conventional models. Across the 60 combinations of three tabular foundation models, two outcome types, and ten sample sizes in our comparison, tabular foundation models with default settings had lower mean error than both conventional family averages in 56 combinations. This recommendation aligns with \citeauthor{neunhoeffer2026small}'s (\citeyear{neunhoeffer2026small}) proposal to use tabular foundation models as a default choice for prediction. Among the three models evaluated, we suggest starting with TabPFN. Like TabDPT, it had lower mean error than both conventional family averages at every sample size for both outcome types, and it ran much faster than TabDPT and TabFM in our analyses. It also returns a full predictive distribution and has already been used in psychological research \citep{ahn2026mindfulness,liang2026walkability}.

LLMs can also be considered when samples are small. Based on our comparison, we suggest considering zero-shot predictions from LLMs when the sample size is roughly 150 or fewer for continuous outcomes, or 500 or fewer for binary outcomes. At these sample sizes, participant characteristics and item wording alone support predictions that approach or exceed the accuracy of conventional models fitted to the available human data \citep[Figure~\ref{fig:fig_learning_curve}; see also][]{li2026realism}. Even when human data from hundreds or thousands of participants are available, zero-shot predictions had lower error than conventional models fitted to the whole training set on some outcomes in our comparison (Figure~\ref{fig:fig_nstar}). The available responses can also be included in the prompt as examples (few-shot learning). In our comparison, examples brought the overall level of the predictions closer to the actual responses but did little to distinguish between participants. We therefore suggest adding examples for continuous outcomes but not for binary outcomes (Figure~\ref{fig:fig_fewshot}). Because human data are available in this setting, candidate tabular foundation models, LLMs with and without examples, and conventional models can be compared on the same test set, and the approach with the lowest error can be selected.

Model choices also depend on the outputs a study requires \citep{shmueli2010explain}. If the research aims include reporting regression coefficients and their confidence intervals, the corresponding regression analysis should be retained. If the aim is to identify which predictors contribute most to prediction, foundation models can be examined with the same permutation importance and SHAP methods used for conventional machine-learning models.

\subsection*{Predicting responses when no human data are available}

Because LLMs can predict responses from participant characteristics and item wording alone, they offer a practical option when human data on the outcome variable have not yet been collected or cannot be obtained. Before collecting human data, predicted responses to candidate stimuli or interventions can guide the selection of materials and set expectations for subsequent measurement \citep{ashokkumar2026experiments}. During questionnaire development, models can also respond to draft items \citep{adhikari2025questionnaires} and explain how they interpret each item, which helps identify ambiguous wording and response difficulties \citep{sturgis2026pretesting}.

When questionnaire length is limited, an existing survey omits items of interest, or the opportunity for measurement has passed \citep{kim2023surveys}, participants' available background information and their responses to other items can predict their responses to the items that were not administered \citep{hwang2023opinions}. LLMs also make it possible to explore responses under conditions that would be ethically difficult to impose, such as instructing participants to harm others \citep{aher2023simulate} or exposing adolescents to cyberbullying \citep{zhang2026adolescent}, and to screen large sets of candidate conditions that would be costly to test individually, such as dozens of health messages \citep{ashokkumar2026experiments}.

Validation takes different forms depending on whether human data can later be collected. When human data will be collected later, predictions can be recorded in advance and evaluated against those data. When human data cannot be obtained, the same prediction procedure can be evaluated on related items that were measured in the study \citep{zhang2026adolescent} or on existing datasets from similar populations, with the human responses withheld from the model and compared against its predictions \citep{kolluri2025socrates}. In these validation checks, model error should be compared against simple baselines such as assigning every participant the item mean \citep{ahn2026surrogates} or predicting from demographic variables alone \citep{park2026selfreports}. If the human validation data include repeated measurements, agreement between model predictions and human responses can also be benchmarked against participants' test-retest agreement across occasions \citep{toubia2025twin}.

Validation should also match the intended downstream use of the predictions. When predictions will be used to study individual differences or relationships among variables, validation can also cover the variance of the predicted responses \citep{bisbee2024synthetic} and the correlations among predicted items \citep{zhang2026adolescent} in addition to individual-level accuracy. For experimental applications, treatment effects estimated from predicted responses can be compared in direction and magnitude with those observed in human experiments \citep{ashokkumar2026experiments}. Finally, varying prompts and generation settings across the options in Table~\ref{tab:language_model_settings} shows how sensitive the conclusions are to specific implementation choices \citep{cummins2026flexibility}.

\section*{Risks and future directions}

Foundation models change what enters a prediction because they draw on pretraining data that researchers cannot inspect alongside the study's own data. Conventional models learn only from the data at hand, so separating the training set from the test set and fixing random seeds controls information leakage (information from the test set entering model fitting) and makes results reproducible. Pretraining data raise three new issues. First, predictions carry the characteristics of the pretraining data. LLMs skew toward the cultures and populations overrepresented in their pretraining text \citep{atari2023humans,wang2025flattening}, and tabular foundation models lose accuracy when the relationships between predictors and outcomes in a study differ from those common in their pretraining tables, such as an outcome that jumps sharply once a predictor crosses a threshold \citep{hollmann2025tabpfn,turkmen2026priors}. Prediction errors may therefore concentrate in underrepresented groups and uncommon relationships among variables. Predictive accuracy can be reported separately for population groups, especially when predictions inform screening or the allocation of resources. Second, pretraining data may already include published scales/datasets and research findings, a problem known as data contamination \citep{han2026contamination}. Contamination mainly affects aggregate results, such as response distributions and effects. Predictions of individual responses and of new study results are affected little. For instance, alignment between simulated and actual individual responses to the Global Preference Survey persisted when items were paraphrased or administered in English \citep{chen2026preferences}, and models predicted experimental results as accurately for unpublished studies as for published ones \citep{ashokkumar2026experiments}. Studies that target aggregate results can test models on data released after the training cutoff and on newly written items. Third, foundation models change quickly, especially for LLMs. Providers update or retire hosted models, so a model with the same name can behave differently within months \citep{chen2024drift}. And newer releases continually replace open-weight LLMs and tabular foundation models. Running open-weight models locally, or archiving model versions, query dates, and raw predictions, helps keep results verifiable.

Our comparison also motivates combining tabular foundation models and LLMs to draw on both the meaning of questionnaire items and the relationships between predictors and outcomes observed within a study. Zero-shot predictions from LLMs draw on the meaning of the questionnaire item and on how people describe and respond to their circumstances in the pretraining text, whereas tabular foundation models use how predictors and outcomes covary in the training set. Few-shot learning combines the two sources within the prompt, but in our comparison the examples mainly moved the overall level of the predictions closer to the actual responses and did little to distinguish between participants (Figure~\ref{fig:fig_fewshot}). Because the relative performance of the models varied widely across our 41 outcomes, combining them could allow human responses to guide how both sources are used. Several recent approaches move in this direction by applying LLMs to generate predictors for tabular foundation models or penalty weights for statistical models \citep{hollmann2023caafe,zhang2025llmlasso}. In applied workflows, an LLM can generate initial predicted ratings from participant characteristics and item wording, or numerical embeddings of participants’ open-ended responses, and those outputs can then enter a tabular foundation model supplied with the available training set as additional predictors. At the architectural level, other models such as TabSTAR \citep{arazi2025tabstar} integrate text encoders (models that convert text into embeddings) directly into tabular foundation models so that a single network processes free text together with numerical values. In either approach, the tabular foundation model learns from a small sample of human responses how the information drawn from text relates to the outcome.

More broadly, although current foundation models were not originally designed for psychological data, psychological researchers have an important role to play in developing and evaluating the next generation of these models. On the development side, general-purpose LLMs are pretrained mostly on web text, and psychological researchers have begun assembling large collections of experiments and surveys to fine-tune foundation models specifically for human choices and questionnaire responses \citep{binz2025centaur,kolluri2025socrates}. For tabular foundation models, synthetic data generators that simulate psychometric structures, such as latent traits measured across noisy items, could likewise produce pretraining tables that match psychological datasets more closely. On the evaluation side, psychometric principles help clarify what counts as a good prediction model. Because human survey responses contain measurement error, comparing model accuracy against participants’ test-retest agreement with their own responses helps interpret prediction errors relative to the consistency of participants’ own responses \citep{toubia2025twin}. Similarly, checking whether predicted responses preserve realistic individual variability and established correlations among constructs \citep{bisbee2024synthetic,zhang2026adolescent} helps distinguish models that capture meaningful individual differences from models that merely predict group averages well.

\section*{Concluding remarks}

Foundation models offer a new approach to predicting human responses: they are pretrained on external data and rely less on human data collected within the current study. When human data on the outcome are available, tabular foundation models offer competitive prediction with small samples and little study-specific hyperparameter tuning. In our comparison, they matched or outperformed tuned conventional models across most sample sizes with their default settings. When no such data are available, LLMs offer initial predictions from participant characteristics and item wording alone. In our comparison, these zero-shot predictions outperformed conventional models fitted to small samples. Adding a few participants’ responses to the prompt as examples lowered the error of LLMs on continuous outcomes by bringing the overall level of the predictions closer to the actual responses, but it did little to distinguish between participants. As human data accumulated, conventional models closed the gap on most outcomes, though the sample size needed to match zero-shot predictions varied widely across outcomes. Beyond structured participant information, LLMs can also predict responses directly from personal narratives and open-ended responses without first coding the text into numerical predictors \citep{wright2026personality,park2026selfreports}. Foundation models therefore expand the predictive toolkit that psychological researchers already use, particularly when samples are small or information is recorded as text.

%%%%%%%%%%%%% Acknowledgements %%%%%%%%%%%%%
\footnotesize

\section*{Data availability}
The datasets analyzed in this study are publicly available from the original publications cited in the main text. Information on data sources and access is provided in the corresponding articles. All responses generated by the LLMs are provided on GitHub at https://github.com/li-zonghan/foundation-model.

\section*{Code availability}
The code used for the analyses is available on GitHub at https://github.com/li-zonghan/foundation-model.

\section*{Author contribution}
Z.L. and F.J. conceived the study and secured funding. Z.L. conducted the analyses and drafted the manuscript. F.J. supervised the project and revised the manuscript.

\section*{Acknowledgements}
F.J. was supported by the Connaught Fund (Grant Number 520245) and Social Sciences and Humanities Research Council (SSHRC) of Canada (Grant Number 215119, 00169), Seed Grant of the International Network of Educational Institutes (Grant Number 522011) and Canada Research Chair program (CRC-2024-00169). Z.L. was supported by Social Sciences and Humanities Research Council (SSHRC) of Canada (702-2026-1468), Google.org, and the Google Cloud Research Credits program for the Gemini Academic Program. The authors thank Yunuo Li and Zhixun Yan from the University of Toronto for their research assistance.

\section*{Declaration of Conflicting Interests}
The authors declare no competing financial or non-financial interests.

%%%%%%%%%%%%%%   Bibliography   %%%%%%%%%%%%%%
%\normalsize
\printbibliography[title={References}]

\clearpage
%%%%%%%%%%%%  Supplementary Figures  %%%%%%%%%%%%
% \clearpage

%%%%%%%%%%%% Supplementary Methods %%%%%%%%%%%%
\onecolumn
\section*{Supplementary material}
\setcounter{table}{0}\renewcommand{\thetable}{S\arabic{table}}
\setcounter{figure}{0}\renewcommand{\thefigure}{S\arabic{figure}}

\begin{table}[!ht]
\centering
\caption{Hardware for running foundation models locally. \textbf{a}, Approximate memory needed for open-weight LLMs. Memory is estimated for the model parameters alone, as the number of parameters times 2 bytes at 16-bit precision and times 0.5 bytes after 4-bit quantization, and rounded. Processing long prompts and many requests at once requires additional memory. Models with a mixture-of-experts design (Qwen3-30B-A3B, Qwen3-235B-A22B, and DeepSeek-V4) use only part of their parameters for each token, but all parameters must be held in memory. \textbf{b}, Hardware on which the tabular foundation models ran in our comparison.}
\label{tab:si_hardware}
\small
\setlength{\tabcolsep}{5pt}
\begin{tabular}{@{}>{\raggedright\arraybackslash}p{0.25\textwidth}>{\raggedleft\arraybackslash}p{0.12\textwidth}>{\raggedleft\arraybackslash}p{0.07\textwidth}>{\raggedleft\arraybackslash}p{0.07\textwidth}>{\raggedright\arraybackslash}p{0.38\textwidth}@{}}
\toprule
\multicolumn{5}{@{}l}{\textbf{a}\enspace Large language models}\\
\addlinespace[2pt]
 & & \multicolumn{2}{c}{\textbf{Memory (GB)}} & \\
\cmidrule(lr){3-4}
\textbf{Model} & \textbf{Parameters} & \textbf{16-bit} & \textbf{4-bit} & \textbf{Typical hardware} \\
\midrule
Gemma 3 4B \citep{gemmateam2025gemma3} & 4B & 8 & 2 & Personal computer with 8\,GB of memory \\
\addlinespace[2pt]
Llama 3.1 8B \citep{grattafiori2024llama3} & 8B & 16 & 4 & Personal computer with 16\,GB of memory (4-bit); single consumer GPU with 24\,GB (16-bit) \\
\addlinespace[2pt]
Gemma 3 27B \citep{gemmateam2025gemma3} & 27B & 54 & 14 & Consumer GPU with 24\,GB or computer with 32\,GB of shared memory (4-bit); data-center GPU with 80\,GB (16-bit) \\
\addlinespace[2pt]
Qwen3-30B-A3B \citep{yang2025qwen3} & 30B (3B active) & 60 & 15 & Consumer GPU with 24\,GB or computer with 32\,GB of shared memory (4-bit); data-center GPU with 80\,GB (16-bit) \\
\addlinespace[2pt]
Llama 3.1 70B \citep{grattafiori2024llama3} & 70B & 140 & 35 & Workstation with 48\,GB of GPU memory (4-bit); server with two or more data-center GPUs (16-bit) \\
\addlinespace[2pt]
Qwen3-235B-A22B \citep{yang2025qwen3} & 235B (22B active) & 470 & 118 & Server with several data-center GPUs \\
\addlinespace[2pt]
DeepSeek-V4-Flash\textsuperscript{\dag} \citep{deepseekai2026deepseekv4} & 284B (13B active) & 570 & 140 & Server with several data-center GPUs \\
\addlinespace[2pt]
Llama 3.1 405B \citep{grattafiori2024llama3} & 405B & 810 & 200 & Server with several data-center GPUs (4-bit); server with eight high-memory data-center GPUs (16-bit) \\
\addlinespace[2pt]
DeepSeek-V4-Pro \citep{deepseekai2026deepseekv4} & 1.6T (49B active) & 3{,}200 & 800 & Several connected servers with data-center GPUs \\
\midrule
\multicolumn{5}{@{}l}{\textbf{b}\enspace Tabular foundation models}\\
\addlinespace[2pt]
\textbf{Model} & \multicolumn{3}{l}{\textbf{Hardware in our comparison}} & \textbf{Notes} \\
\midrule
TabPFN-3 \citep{hollmann2025tabpfn} & \multicolumn{3}{>{\raggedright\arraybackslash}p{0.30\textwidth}}{Laptop (Apple M4 Pro, built-in GPU)} & Model files of about 0.2\,GB each for classification and regression; also available through a hosted service \citep{priorlabs2026client} \\
\addlinespace[2pt]
TabDPT-1.3 \citep{ma2025tabdpt} & \multicolumn{3}{>{\raggedright\arraybackslash}p{0.30\textwidth}}{One NVIDIA A100 GPU (40\,GB)} & Each prediction uses at most 2,048 participants from the training set, retrieved as those most similar to the new participant \\
\addlinespace[2pt]
TabFM-1.0.0 \citep{TabFM} & \multicolumn{3}{>{\raggedright\arraybackslash}p{0.30\textwidth}}{One NVIDIA A100 GPU (40\,GB)} & Run in bfloat16 precision, which requires a GPU that supports it \\
\bottomrule
\end{tabular}

\vspace{3pt}
\begin{minipage}{0.92\textwidth}
\footnotesize
\textsuperscript{\dag}Used in our comparison through the provider's API.
\end{minipage}
\end{table}

\subsection*{Supplementary Note S1. Running a tabular foundation model}

In the example below, \texttt{X\_train} and \texttt{y\_train} contain the training set's predictors and satisfaction ratings, and \texttt{X\_new} contains the new participants' predictors.

\begin{lstlisting}[language=Python,basicstyle=\ttfamily\small,breaklines=true,columns=fullflexible]
from tabpfn import TabPFNRegressor

model = TabPFNRegressor()        # Use default settings
model.fit(X_train, y_train)      # Store the training set; no parameter updates
y_pred = model.predict(X_new)    # Predict new participants' satisfaction
\end{lstlisting}

\subsection*{Supplementary Note S2. Calling an LLM through an API}

In this example, the system prompt stays the same across requests, while the program fills in a user-prompt template for each participant. The example below uses an OpenAI-compatible interface to request one life-satisfaction prediction for a participant.

\begin{lstlisting}[
    language=Python,
    basicstyle=\ttfamily\footnotesize,
    commentstyle=\normalfont\footnotesize,
    showstringspaces=false,
    keepspaces=true,
    columns=fullflexible,
    breaklines=true,
    breakatwhitespace=true,
    breakindent=1em
]
from openai import OpenAI

# Connect to the service using your address and key.
client = OpenAI(
    base_url="YOUR_SERVICE_URL", api_key="YOUR_API_KEY"
)

# Keep task instructions fixed across participants.
SYSTEM_PROMPT = (
    "Using the information provided, predict how this participant would answer the survey question. Return only one integer within the response scale, without an explanation."
    )

# Fill this template with each participant's information.
USER_TEMPLATE = (
    "This participant is {age} years old, is {employment}, experiences {financial_strain} financial strain, and has {social_support} social support.\n
    Question: Overall, how satisfied are you with your life at present?\n
    Please answer from 0 to 10, where 0 means completely dissatisfied and 10 means completely satisfied."
)

p = dict(age=45, employment="employed",
         financial_strain="moderate", social_support="strong")

# Submit one participant; use temperature if supported.
reply = client.chat.completions.create(
    model="YOUR_MODEL_NAME",
    messages=[
        {"role": "system", "content": SYSTEM_PROMPT},
        {"role": "user", "content": USER_TEMPLATE.format(**p)}
    ],
    temperature=0,
)
answer = reply.choices[0].message.content  # e.g., "7"
\end{lstlisting}

\begingroup
\footnotesize
\setlength{\LTcapwidth}{\textwidth}
\setlength{\tabcolsep}{4pt}
\renewcommand{\arraystretch}{1.08}
\begin{longtable}{@{}>{\raggedright\arraybackslash}p{0.17\textwidth}>{\raggedright\arraybackslash}p{0.07\textwidth}>{\raggedright\arraybackslash}p{0.62\textwidth}>{\raggedleft\arraybackslash}p{0.07\textwidth}@{}}
\caption{Datasets, predictors, and outcomes in the model comparison. All participants were US adults in the control conditions of the original studies. The predictors listed for each dataset were supplied to every model, as table columns for conventional models and tabular foundation models and as a written participant description for LLMs. $n$ is the number of control participants with data on the outcome.}
\label{tab:si_studies}\\
\toprule
\textbf{Outcome} & \textbf{Type} & \textbf{Measure} & \textbf{$n$} \\
\midrule
\endfirsthead
\multicolumn{4}{@{}l}{\textit{Supplementary Table~\thetable\ (continued)}}\\
\toprule
\textbf{Outcome} & \textbf{Type} & \textbf{Measure} & \textbf{$n$} \\
\midrule
\endhead
\midrule
\multicolumn{4}{r@{}}{\textit{Continued on next page}}\\
\endfoot
\bottomrule
\endlastfoot
\multicolumn{4}{@{}p{0.95\textwidth}@{}}{\textbf{Depression} \citep{kaveladze2026depression}. Control: passive control condition, baseline survey ($N = 1{,}504$). Predictors: age, gender, race, ethnicity, education, household income, relationship status, political party, employment status, disability, subjective social status, self-reported struggle with depression and its duration, and current sources of support.}\\[2pt]
Depressive symptoms & Cont. & PHQ-9 sum score (0--27) & 1,504 \\
Hope (pathways) & Cont. & State Hope Scale, pathways subscale sum (3--24) & 1,504 \\
Actions and thoughts & Cont. & Frequency of Actions and Thoughts Scale sum (0--48) & 1,504 \\
\addlinespace[4pt]
\multicolumn{4}{@{}p{0.95\textwidth}@{}}{\textbf{Gratitude} \citep{coles2026gratitude}. Control: three control conditions pooled ($N = 529$). Predictors: age, education, residential moves during three periods of childhood and adolescence, sex, social class, marital status, place where the participant grew up, belief in God, religious identity, and importance of religion.}\\[2pt]
Positive affect & Cont. & Composite score (1--7) & 529 \\
Negative affect & Cont. & Composite score (1--7) & 529 \\
Optimism & Cont. & Composite score (1--7) & 529 \\
Envy & Cont. & Composite score (1--7) & 529 \\
Indebtedness & Cont. & Composite score (1--7) & 529 \\
Life satisfaction & Cont. & Composite score (1--7) & 529 \\
\addlinespace[4pt]
\multicolumn{4}{@{}p{0.95\textwidth}@{}}{\textbf{Vaccination intentions, Experiment 1} \citep{allen2024vaccine}. Control: control condition ($N = 1{,}782$). Predictors: age, gender, political preference, COVID-19 vaccination status, booster status, and vaccination of children aged 5 or older.}\\[2pt]
Vaccination intention & Cont. & Mean of the post-treatment COVID-19 vaccination-intention items the participant answered (0--100) & 1,782 \\
\addlinespace[4pt]
\multicolumn{4}{@{}p{0.95\textwidth}@{}}{\textbf{Vaccination intentions, Experiment 2} \citep{allen2024vaccine}. Control: ten control conditions pooled ($N = 894$). Predictors: as in Experiment 1, plus vaccination of children under 5.}\\[2pt]
Vaccination intention & Cont. & Mean of the post-treatment COVID-19 vaccination-intention items the participant answered (0--100) & 894 \\
\addlinespace[4pt]
\multicolumn{4}{@{}p{0.95\textwidth}@{}}{\textbf{Climate intervention tournament, US sample} \citep{vlasceanu2024climate}. Control: US participants in the control condition ($N = 669$). Predictors: age, gender, education, subjective socioeconomic status, ownership of seven household assets, political orientation on social and on economic issues, and perceived scientific consensus on climate change.}\\[2pt]
Climate belief & Cont. & Mean of four belief items (0--100) & 668 \\
Policy support & Cont. & Mean of nine climate-policy support items (0--100) & 662 \\
Tree-planting task & Cont. & Number of task pages completed (0--8) & 669 \\
\addlinespace[4pt]
\multicolumn{4}{@{}p{0.95\textwidth}@{}}{\textbf{Climate messages} \citep{voelkel2026climate}. Control: three neutral control conditions pooled ($N = 3{,}183$). Predictors: age, gender, race, education, region, party identification, and positions on taxes, immigration, abortion, and guns.}\\[2pt]
Climate belief & Cont. & Mean post-treatment belief score (0--100) & 3,109 \\
Climate concern & Cont. & Mean post-treatment concern score (0--100) & 3,118 \\
Policy support & Cont. & Mean post-treatment policy-support score (0--100) & 3,116 \\
Behavioral intentions & Cont. & Mean post-treatment intention score (0--100) & 3,105 \\
Donation & Cont. & Amount allocated to climate organizations (0--100) & 3,046 \\
\addlinespace[4pt]
\multicolumn{4}{@{}p{0.95\textwidth}@{}}{\textbf{Climate advocacy} \citep{goldwert2026advocacy}. Control: control condition ($N = 1{,}739$). Predictors: age, gender, education, income, region, party identification, social and economic political ideology, and subjective socioeconomic status.}\\[2pt]
Newsletter sign-up & Bin. & Signed up for a climate newsletter & 1,739 \\
Video sharing & Bin. & Willing to share a climate video & 851 \\
Petition & Bin. & Signed a methane petition & 1,210 \\
Letter to representative & Bin. & Wrote a substantive letter to an elected representative & 1,736 \\
Demonstrations & Cont. & Commitment to join climate demonstrations (0--100) & 1,218 \\
Conversations & Cont. & Commitment to talk with others about climate change (0--100) & 1,213 \\
Political campaign & Cont. & Willingness to join a political campaign (0--100) & 1,216 \\
Climate candidates & Cont. & Commitment to support climate candidates (0--100) & 1,144 \\
Bank switching & Cont. & Commitment to move money from a bank that funds fossil fuels (0--100) & 950 \\
Donation & Cont. & Donation to an environmental organization, rescaled from \$0--\$10 to 0--100 & 1,212 \\
Flying less & Cont. & Commitment to fly less (0--100) & 740 \\
Eating less beef & Cont. & Commitment to eat less red meat (0--100) & 1,082 \\
\addlinespace[4pt]
\multicolumn{4}{@{}p{0.95\textwidth}@{}}{\textbf{Climate action} \citep{sinclair2025climate}. Control: control condition ($N = 850$). Predictors: age, gender, Hispanic or Latinx identity, race and ethnicity, education, household income, savings, subjective socioeconomic status, political affiliation, ideology, and party identification. For the petition outcome, the petitions displayed to the participant were also included.}\\[2pt]
Self-efficacy & Cont. & Composite score (1--5) & 850 \\
Perceived action impact & Cont. & Mean rated climate benefit of 12 actions (1--7) & 850 \\
Petition & Bin. & Signed at least one of three displayed petitions & 850 \\
Donation & Bin. & Donated any amount to a climate organization & 850 \\
Human causation & Bin. & Believes climate change is mostly or entirely caused by humans & 850 \\
\addlinespace[4pt]
\multicolumn{4}{@{}p{0.95\textwidth}@{}}{\textbf{Policy persuasion} \citep{broockman2024messages}. Control: participants assigned once to the control condition with a valid response ($N = 5{,}903$). Predictors: age, gender, region, college degree, race and ethnicity, household income, political ideology, party identification, financial situation, religion, religiosity, four social dominance and right-wing authoritarianism items, and the policy the participant was asked about (21 policies).}\\[2pt]
Policy support & Bin. & Supports the policy in the assigned item & 5,903 \\
\addlinespace[4pt]
\multicolumn{4}{@{}p{0.95\textwidth}@{}}{\textbf{Antidemocratic attitudes} \citep{voelkel2024democracy}. Control: Democrats and Republicans in the null control condition ($N = 5{,}691$). Predictors: age, gender, race, education, ideology, party identification, and pretreatment importance of partisan identity.}\\[2pt]
Partisan animosity (thermometer) & Cont. & Out-party animosity from a feeling thermometer (0--100) & 5,566 \\
Partisan animosity (dictator game) & Cont. & Out-party animosity from a dictator game (0--100) & 5,568 \\
Antidemocratic attitudes & Cont. & Mean antidemocratic-attitude score (0--100) & 5,556 \\
Support for partisan violence & Cont. & Mean support-for-partisan-violence score (0--100) & 5,556 \\
\end{longtable}
\endgroup

\subsection*{Supplementary Note S3. Implementation details}

\textit{Model versions.} The tabular foundation models were TabPFN version 3 (Python package \texttt{tabpfn} 8.1.0), TabDPT version 1.3, and TabFM version 1.0.0, each run with its default settings. The LLMs were accessed through their providers' APIs as \texttt{gpt-5.6-luna}, \texttt{gemini-3.6-flash}, and \texttt{deepseek-v4} (DeepSeek-V4-Flash).

\textit{Prompts and generation.} For each participant, the prompt described the predictors listed in Supplementary Table~\ref{tab:si_studies} in words and presented the outcome items with their original wording and response options. A fixed system instruction asked the model to predict how the described person would respond and to return the responses in a fixed JSON format. When an outcome combined several items, the model responded to each item, and the responses were combined with the original study's scoring rule, so predicted and observed outcomes were on the same scale. We used the default temperature of each LLM, and we did not request a reasoning mode. Each participant in the test set was submitted five times with different request seeds, and each repetition was scored separately. The prompt templates for every dataset are provided with the code.

\textit{Example of a zero-shot prompt.} The prompt below was used to predict one participant's response on a continuous outcome that combined three items. It consists of the system instruction, which was the same for every participant in the dataset, followed by a message that describes the participant and presents the survey materials and questions.

\begin{lstlisting}[
    basicstyle=\ttfamily\footnotesize,
    showstringspaces=false,
    columns=fullflexible,
    breaklines=true,
    breakatwhitespace=true,
    frame=single
]
[system]
You are an expert at predicting how specific individuals answer surveys. You will be given a profile that contains factual background and prior questionnaire responses, as well as materials that are part of the survey context. Your goal is to predict how this specific person would likely think, feel, and respond in this situation, given their background and the materials they are presented with. The survey materials are reproduced verbatim; any second-person wording in them refers to the person whose response you are predicting, not to you. Prioritize consistency with the person's background and prior responses rather than general norms or idealized answers. Follow the response format EXACTLY as requested (e.g., JSON only). No extra keys, no comments, no markdown, no trailing text. Treat each question as part of the same survey session; keep predictions internally consistent with the profile and your previous predictions.

[user]
# YOUR PROFILE

A 21-year-old man living in the US in the Northeast with an education of High school diploma / GED where the person answered the question 'Please select which race / ethnicity you most identify as.' as 'White / Caucasian', the person usually thinks of themselves as a Closer to Republican Party, the person indicated that 'The U.S. government should prevent access to abortion.', the person indicated that 'The U.S. government should not provide a path to citizenship for undocumented immigrants.', the person indicated that 'The U.S. government should prevent restrictions on gun ownership.', the person indicated that 'The U.S. government should increase taxes on the wealthiest Americans.'.

---

# SURVEY MATERIALS

---

Different Types of Dances

Dance, a universal form of expression, encompasses a diverse array of styles and traditions, each brimming with unique characteristics and cultural significance. From the refined movements of classical ballet to the vivacious rhythms of Latin dances and the dynamic energy of hip-hop, the world of dance offers a rich tapestry of experiences for enthusiasts of all backgrounds.

Classical ballet, with its graceful movements and precise technique, epitomizes elegance and storytelling, with iconic productions like Swan Lake and The Nutcracker captivating audiences worldwide. On the other hand, contemporary dance thrives on innovation and fluidity, blending elements from various styles to create cutting-edge choreography that challenges conventional boundaries.

Latin dances such as salsa, tango, and samba exude the passionate spirit and infectious joy of Latin American cultures, fostering connections and celebrations through movement and music. Meanwhile, hip-hop, rooted in African-American and urban communities, pulsates with its high-energy performances and expressive gestures, encompassing a wide range of styles from breaking to popping and locking.

Beyond these well-known genres, ballroom, jazz, tap, and folk dances each boast their own rich heritage and artistic nuances, while contemporary cultural dances continue to evolve and reflect the ever-changing global landscape.

In essence, the diverse world of dance serves as a canvas for human expression, allowing dancers to convey emotions, tell stories, and forge connections with audiences in deeply resonant ways.

Through its universal language, dance transcends cultural barriers, uniting people of different backgrounds and fostering understanding and appreciation for our shared humanity. It stands as a testament to the enduring power of creativity and connection in our world. Dance serves as a bridge between generations, preserving heritage while also embracing innovation and evolution. Moreover, it offers individuals a form of self-expression and liberation, allowing them to communicate emotions and experiences beyond words. As such, dance has the potential to inspire, uplift, and transform both individuals and communities.

---

# SURVEY QUESTION

Q1: How serious a problem is climate change?
Response scale: integer, 0-Not at all to 100-Extremely.

Q2: How concerned are you about climate change?
Response scale: integer, 0-Not at all to 100-Extremely.

Q3: Relative to other issues facing the US, how important is climate change?
Response scale: integer, 0-The least important issue to 100-The most important issue.

---

# RESPONSE FORMAT

Respond in the following JSON format only, with no additional text:
{"Q1": <number>, "Q2": <number>, "Q3": <number>}
\end{lstlisting}

For few-shot learning, with 5 or 10 examples, each participant in the test set was shown the participants in the 25-participant subsample who were most similar to them on the predictors. Similarity was the Euclidean distance between two participants' predictor values, computed on the same predictors and with the same preprocessing as for the other model families: numeric predictors were median-imputed and standardized within the 25-participant subsample, and categorical predictors were coded as indicator variables. The outcome was not used in the distance, so the selection drew only on information that was also available for the participant being predicted. With 25 examples, every participant in the test set was shown all 25 participants in the subsample. In every condition the examples appeared in one fixed order for each outcome, so the conditions differed only in which participants were shown.

\textit{Example of a few-shot prompt.} The prompt below was used to predict a participant's response on a continuous outcome from another dataset with 5 examples. The examples were appended to the system instruction, and the rest of the prompt was identical to the zero-shot prompt for the same participant. Three of the five examples are omitted here for brevity.

\begin{lstlisting}[
    basicstyle=\ttfamily\footnotesize,
    showstringspaces=false,
    columns=fullflexible,
    breaklines=true,
    breakatwhitespace=true,
    frame=single
]
[system]
[System instruction; see the zero-shot example above]

---

# EXAMPLES FROM OTHER PARTICIPANTS

Below are the profiles of 5 other participants in the same survey and their actual answers to the survey question you will be asked about. Each answer is labelled with the question wording that participant saw.

## Participant 1
A 73-year-old man living in the US where the person described their political preference as 'Republican', the person answered the question 'Have you received a vaccine to prevent COVID-19?' as 'Yes, I have had at least one shot of a COVID-19 vaccine', the person answered the question 'Have you received an additional "booster" shot of a COVID-19 vaccine after completing your initial 1 or 2 dose vaccine series?' as 'Yes'.
Actual answers:
- Imagine that a new COVID-19 strain, the Sigma variant, arises and achieves immune escape. Drug companies develop a new version of the COVID-19 vaccine that is effective against Sigma. How likely would you be to get the new vaccine? (0-100): 81
- Imagine that you had a child between 5 and 18 years old. How likely is it that you would vaccinate your child with the COVID-19 vaccine? (0-100): 86

## Participant 2
A 71-year-old man living in the US where the person described their political preference as 'Strongly Democratic', the person answered the question 'Have you received a vaccine to prevent COVID-19?' as 'Yes, I have had at least one shot of a COVID-19 vaccine', the person answered the question 'Have you received an additional "booster" shot of a COVID-19 vaccine after completing your initial 1 or 2 dose vaccine series?' as 'Yes'.
Actual answers:
- Imagine that a new COVID-19 strain, the Sigma variant, arises and achieves immune escape. Drug companies develop a new version of the COVID-19 vaccine that is effective against Sigma. How likely would you be to get the new vaccine? (0-100): 100
- Imagine that you had a child between 5 and 18 years old. How likely is it that you would vaccinate your child with the COVID-19 vaccine? (0-100): 100

[Participants 3 to 5 omitted]

[user]
# YOUR PROFILE

A 68-year-old man living in the US where the person described their political preference as 'Democratic', the person answered the question 'Have you received a vaccine to prevent COVID-19?' as 'Yes, I have had at least one shot of a COVID-19 vaccine', the person answered the question 'Have you received an additional "booster" shot of a COVID-19 vaccine after completing your initial 1 or 2 dose vaccine series?' as 'Yes'.

---

# SURVEY MATERIALS

---

The respondent was randomly assigned to view one of 10 control URLs consisting of entertainment and news content. The item was presented as a headline accompanied by a picture or video, if applicable, in the style of content seen on social media. The respondent could not advance to the next screen for at least 15 seconds.

---

# SURVEY QUESTION

Q1: Imagine that a new COVID-19 strain, the Sigma variant, arises and achieves immune escape. Drug companies develop a new version of the COVID-19 vaccine that is effective against Sigma. How likely would you be to get the new vaccine?

Q2: Imagine that you had a child between 5 and 18 years old. How likely is it that you would vaccinate your child with the COVID-19 vaccine?

Response scale: integer, 0-"Definitely No" to 100-"Definitely Yes".

---

# RESPONSE FORMAT

Respond in the following JSON format only, with no additional text:
{"Q1": <number>, "Q2": <number>}
\end{lstlisting}

\textit{Preprocessing.} All transformations of the predictors were estimated within each subsample and then applied to the test set, so that no information from the test set entered model fitting. Missing values of continuous predictors were replaced with the subsample median, missing categorical values were coded as a separate category, and categorical predictors were dummy coded. Continuous predictors were standardized for the statistical models.

\textit{Hyperparameter selection.} For LASSO and L1-penalized logistic regression, five-fold cross-validation within each subsample chose the penalty strength from a path of 100 values. For random forest, XGBoost, and LightGBM, five-fold cross-validation compared 24 candidate settings and kept the one with the lowest MAE for continuous outcomes or the highest balanced accuracy for binary outcomes. The candidates varied tree depth, minimum leaf size, the share of predictors or participants used for each tree, the learning rate, and regularization strength. OLS and logistic regression have no hyperparameters, and the tabular foundation models ran with their default settings.

\begin{figure}[!ht]
\centering
\includegraphics[width=\textwidth]{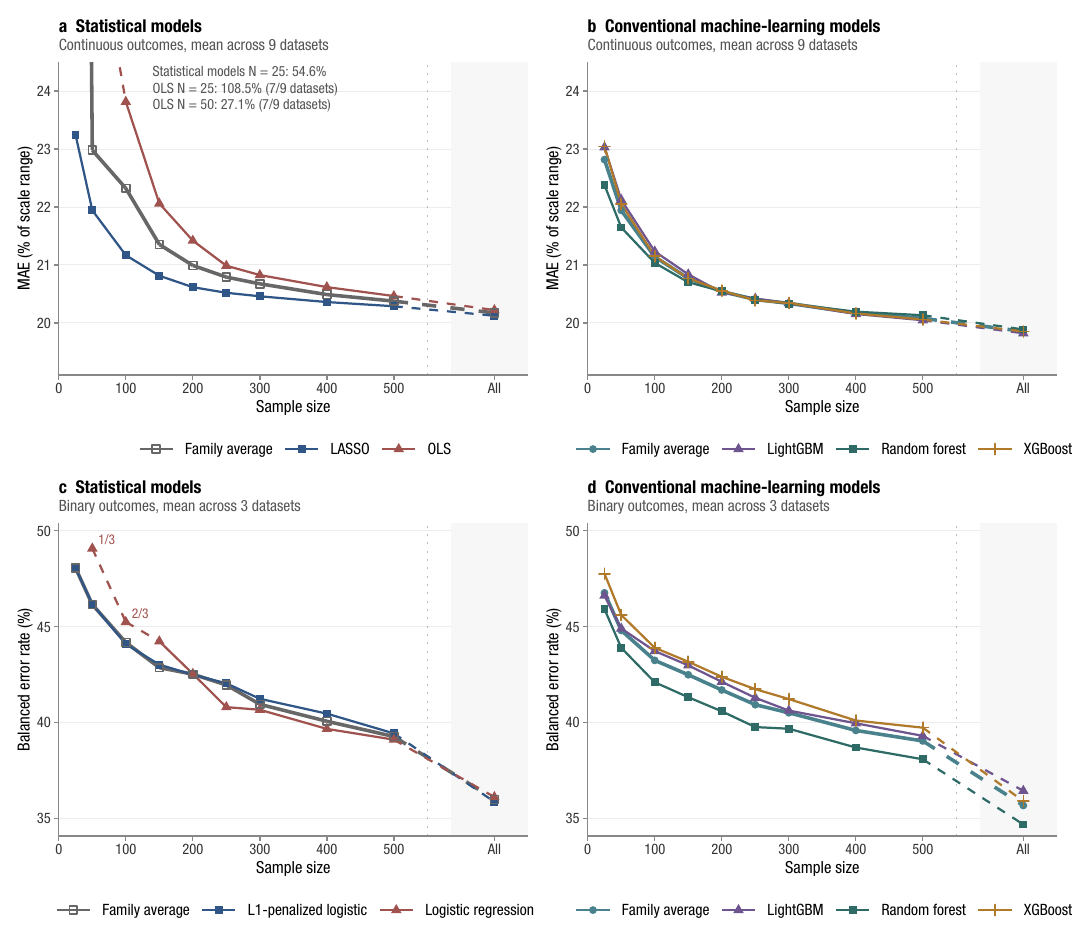}
\caption{\textbf{Predictive accuracy of individual conventional models across sample sizes.} \textbf{a,b}, Continuous outcomes, evaluated by MAE as a percentage of the outcome scale range. \textbf{c,d}, Binary outcomes, evaluated by balanced error rate. Thick lines repeat the statistical-model and conventional machine-learning family averages shown in Figure~\ref{fig:fig_learning_curve}. Errors are averaged over the subsamples in which a model was fitted, then within datasets, and then across datasets with equal weights. OLS could not be fitted in two of the nine continuous-outcome datasets at 25 and 50 participants; its errors at these sizes lie above the plotted range and are listed in panel a. Logistic regression could not be fitted in any binary-outcome dataset at 25 participants, in two of the three datasets at 50 participants, and in one at 100 participants. Fractions next to points give the number of datasets contributing. Dashed segments connect points based on incomplete sets of datasets or connect 500 participants to the whole training set.}
\label{fig:si_individual}
\end{figure}

\textit{Failed fits.} When the OLS design matrix was rank deficient, or logistic regression failed to converge or separated the two categories completely, the fit was recorded as failed and excluded from the averages. No other model was substituted. Supplementary Figure~\ref{fig:si_individual} shows the sample sizes at which this occurred.

\clearpage

\begin{table*}[!ht]
\centering
\caption{Key concepts.}
\label{tab:glossary}
\small
\setlength{\tabcolsep}{4pt}
\renewcommand{\arraystretch}{1.05}
\begin{tabularx}{\textwidth}{@{}
>{\raggedright\arraybackslash}p{0.19\textwidth}
>{\raggedright\arraybackslash}X
>{\raggedright\arraybackslash}p{0.17\textwidth}@{}}
\toprule
\textbf{Term used here} & \textbf{Meaning} & \textbf{Also called} \\
\midrule

\multicolumn{3}{@{}l}{\textbf{Prediction and evaluation}} \\
Predictors and outcome
& The participant characteristics used to make a prediction, and the response being predicted (e.g., age and social support; life satisfaction).
& Features and target; inputs and outputs \\
Test set
& Participants whose responses are withheld from model fitting and used only to evaluate predictions.
& Held-out data \\
Whole training set
& All participants with data on the outcome who are not in the test set.
& --- \\
Continuous and categorical outcomes
& Outcomes analyzed as scores (e.g., a 0--10 rating) or as categories (e.g., support vs.\ oppose). Categorical outcomes with two categories are binary.
& Regression and classification problems \\
Mean absolute error
& The average absolute difference between predicted and observed scores, expressed here as a percentage of the scale range.
& MAE \\
Balanced error rate
& $100 \times (1 - \text{balanced accuracy})$. Balanced accuracy is the mean of sensitivity and specificity, so both categories count equally regardless of the base rate.
& --- \\
Overfitting
& Capitalizing on chance: a model reproduces patterns specific to the training set that do not hold for new participants.
& --- \\
Cross-validation
& Repeatedly setting aside part of the training set as a validation set, fitting a model to the remaining participants, and evaluating predictions on that part. This procedure can be used to compare and select hyperparameter settings.
& --- \\
Parameters
& The numbers in a model that determine its predictions, such as regression coefficients or the weights of a neural network. Training estimates their values from data, and the resulting values are the parameter estimates.
& Weights (in neural networks) \\
Hyperparameters
& Model settings, such as tree depth or the LASSO penalty strength, specified before fitting. Comparing candidate settings and selecting among them is called hyperparameter tuning.
& Tuning parameters \\
Learning curve
& Predictive accuracy plotted against sample size.
& --- \\
\addlinespace[3pt]

\multicolumn{3}{@{}l}{\textbf{Conventional models}} \\
Statistical models
& Linear and logistic regression and their LASSO-penalized versions.
& Linear models \\
Conventional machine-learning models
& Tree ensembles that combine many decision trees: random forest, XGBoost, and LightGBM.
& Tree-based models \\
\addlinespace[3pt]

\multicolumn{3}{@{}l}{\textbf{Large language models}} \\
Token
& The unit of text an LLM reads and generates: a word, part of a word, a digit, or a punctuation mark.
& --- \\
Temperature
& A setting that controls the randomness of next-token selection during generation.
& Sampling temperature \\
\bottomrule
\end{tabularx}
\end{table*}

%%%%%%%%%%%%%%%%   End   %%%%%%%%%%%%%%%%
%\end{multicols}  % Method B for two-column formatting (doesn't play well with line numbers), comment out if using method A
\end{document}